# Emergent correlated vortex states from intrinsic structural modulation in BSCCO single crystals

Sourav M. Karan[1], Tamoghna Chattoraj[1], Debanjan Bhattacharyya[1], Shashank Srivastava[2], Roshan K. Kushwaha[2], R.P.Singh[2], S. S. Banerjee[1,]*

*[1]Department of Physics, Indian Institute of Technology Kanpur, Kanpur, Uttar Pradesh 208016, India*

*[2]Department of Physics, Indian Institute of Science Education and Research Bhopal, Bhopal 462066, India*

***Corresponding author email ID: satyajit@iitk.ac.in**

## Abstract:

Intrinsic structural modulation can provide a correlated energy landscape for organizing collective vortex states in unpatterned superconductors. Here, we demonstrate a hierarchy of vortex-matching and fractional submatching states in Bi-2223 single crystals arising from their intrinsic structural modulation. High-resolution structural characterization reveals a coherent modulation in as-grown crystals, while oxygen annealing reduces its wavelength and spatial coherence. Reproducible anomalies in bulk magnetization, corroborated by critical-current peaks, reveal a hierarchy of commensurability ratios extending from (1/8) down to (1/82), remarkably deep into the low-fractional-matching regime. Oxygen annealing is accompanied by a transformation of the discrete matching hierarchy into a diffuse, multiscale vortex response. A minimal interacting-vortex model captures primary, fractional and interstitial configurations and establishes their geometrical correspondence with the observed hierarchy, but does not fully account for the persistence of the lowest-filling states. This points to additional collective physics governing the stability of very low-density vortex configurations, beyond the conventional interplay of vortex–vortex interactions and periodic pinning. Our findings reveal how intrinsic structural complexity can serve as a functional energy landscape for organizing correlated many-body states, offering a materials-based route to controlling collective phenomena that complements externally imposed periodic patterning.

Strongly correlated quantum materials are highly susceptible to lattice deformation, local strain, and structural inhomogeneity, which can profoundly modify their electronic ground state [1-3]. In Cuprate high-$T_c$ superconductors (HTSC’s), strain, oxygen stoichiometry variations, and structural modulation are known to strongly influence the superconducting gap, local electronic structure, charge distribution, and vortex dynamics [4-13]. Can these intrinsic structural complexities generate correlated vortex states in superconductors?

Vortices are sensitive to local variations in superconducting condensation energy arising from strain, oxygen disorder, structural distortion, and electronic inhomogeneity [5,11-29], and often intrinsic pinning destroys long-range order in the vortex state. Artificially engineered periodic pinning arrays produced via lithographic techniques, focused ion beams, or nanoporous templates [30-39], generate vortex commensurability effects when the inter-vortex spacing $a_0 \sim \sqrt{\Phi_0/H}$ becomes a rational multiple of the periodicity $d$ of the pinning centres (magnetic flux quantum : $\Phi_0 = 2.07 \times 10^{-15}$ T-m$^2$, $H$ : magnetic field). At commensurate locking conditions, whenever a periodic vortex configuration matches the periodic pinning array, there are peaks in magnetisation $M$ [30-39] and the critical current density ($J_c$). Such correlated vortex configurations occur at characteristic fields corresponding to integer and fractional filling conditions [40,41] $f = H/H_\phi = l/n$, where $H_\phi$ is the matching field and $l, n$ are integers. Recent studies have also investigated new engineered pinning landscapes [42,43]. However, engineering pinning landscapes involves complex lithographic patterning or irradiation processes that perturb the superconducting state itself, which is undesirable.

BSCCO cuprates intrinsically possess structural modulation along the crystallographic $b$-axis [4-9,13]. This modulation originates from lattice mismatch between the BiO layers and $CuO_2$ planes, oxygen interstitials, and local strain relaxation within the layered structure [9-13,22,24,25]. STM studies suggest that the superconducting gap also modulates with the same characteristic periodicity [9-13], indicating a link between structural modulation and the superconducting order parameter. Although the electronic consequences of the structural modulation have been investigated, its influence on collective vortex organisation remains largely unexplored.

Here, we demonstrate that intrinsic structural modulation in BSCCO generates correlated vortex sub-matching effects without external nano-patterning. Using HRTEM, SAED, XRD, and magnetisation measurements, we show that Bi–2223 single crystals host an intrinsic correlated structural modulation with a period of ~ 28Å. Distinct peaks in $M(H)$ and $J_c(H)$ reveal vortex-matching signatures associated with intrinsic structure modulation, reminiscent of artificial periodic pinning arrays, with fractional filling ratios spanning (1/8) down to (1/82), remarkably deep into the low-filling regime. In oxygen-annealed crystals, changes in the modulation wavelength and spatial coherence are accompanied by a transformation of the discrete matching hierarchy into a diffuse, multiscale vortex response. A minimal interacting-vortex model captures primary, fractional, and interstitial configurations and establishes a geometrical correspondence with the observed hierarchy. However, it does not fully account for the observed very low fractionally filled states, pointing to additional collective mechanisms beyond conventional vortex–vortex interactions and periodic pinning. Our results establish intrinsic structural complexity as a complementary, materials-based route to organizing correlated vortex states without externally fabricated pinning arrays.

We have grown single crystals of Bi-2223($Bi_2Sr_2Ca_2Cu_3O_8$) using optical floating-zone method (See supplementary section, SI-1(a)). The as-grown crystals are hereafter referred to as X crystal. A few of the X crystals were subsequently annealed in pure oxygen atmosphere under continuous positive pressure at 800 °C for 22 days and are referred to as the Y crystal. The X, Y samples on which measurements are reported here are 0.66 mm × 0.85 mm × 0.05 mm (2.535 mg), $T_{c0} \sim (90.0 \pm 1.0)K$ and 1.37 mm × 1.25 mm × 0.21 mm (1.0 mg), $T_{c0} \sim (77.4 \pm 1.0)K$, respectively. Structural characterisation was performed using X-ray diffraction (XRD), high-resolution transmission electron microscopy (HRTEM), and selected-area electron diffraction (SAED)[44]. X-ray diffraction and Laue diffraction measurements confirm high crystalline quality and c-axis–oriented growth for both X and Y (see SI-1(b) and (c)). We first study the lattice structures in X, Y crystals.

Atomic-resolution HRTEM reveals a pronounced incommensurate structural modulation along the crystallographic $b$-axis in crystals X and Y (Figs. 1(a), 1(c)). In X, the modulation is more pronounced, and it remains highly coherent over extended regions with a characteristic wavelength $\lambda_{sm} \approx 28.8 \pm 1.9$Å. In the $O_2$-annealed Y sample, there is a reduced modulation wavelength of $\sim 14.0 \pm 1.0$Å and a substantially weaker spatial coherence. Independent evidence for modulation in our samples X is seen in the satellite reflections surrounding the principal diffraction spots in the SAED patterns (Figs. 1(b), (d)). The satellite reflections in X are substantially sharper with average FWHM $\sim 0.152$ $nm^{-1}$ and more intense than those in Y, which shows a broader FWHM $\sim 0.238$ $nm^{-1}$ (Fig. 1(b) and (d), inset) indicating, a greater coherence in the structural modulation in the as-grown crystal X compared to Y. Infact the patterns are highly diffuse or absent when SAED is recorded across different regions of Y (see SI-1(e)), suggesting a partial loss of modulation coherence with $O_2$-annealing, and that the modulations are more local in Y unlike that in X. Comparable incommensurate modulations found in Bi-2212 cuprates are generally attributed to the lattice misfit between BiO/SrO rock salt structure and CuO-Ca perovskite layers, together with oxygen non-stoichiometry and consequent strain relaxation within the layered structure [6,7,19,45]. Our structural characterisation suggests that an additional microscopic contribution may arise from coherent Bi-2212/Bi-2223 intergrowths. Analysis of the XRD reflections and XPS spectra (SI-2) indicates that X contains coexisting Bi-2223 and Bi-2212 phases with an approximate phase ratio of $\sim 1:3$, whereas $O_2$ - annealing strongly suppresses the Bi-2223 fraction in Y, yielding a predominantly Bi-2212 crystal (see SI-1(d) and SI-2), with Bi-2223:Bi-2212 in the ratio of ~ 1:6. Such intergrowth while growing Bi – 2223 is not unexpected as the stability regions of Bi-2212 and Bi-2223 phases substantially overlap [46-48]. We therefore propose that spatially periodic intergrowths provide an additional spatially correlated strain field that may contribute to the structural modulation in BSCCO. We next investigate whether such an intrinsically modulated structural landscape can organise vortices into correlated commensurate states.

Unlike conventional high-$T_c$ superconductors, the magnetisation hysteresis $M(H)$ loop of X at 15 K in Fig.2(a), exhibits multiple peak features, symmetrically distributed about $H = 0$ T, while in Y, the loop is smooth (see SI-4 at other $T$). The fields $H$ where the pronounced peak structures are observed, are labelled with the value of the commensurability ratio $r = 1/n$, where $n = \text{nearest integer of } [\frac{a_0}{\lambda_{SM}}]$. The critical current density $J_c(H)$, extracted using the Bean model [49] from the width of $M(H)$ loops, also shows similar peaks at $r$ (SI-4). The peaks in X diminish with increasing $T$ and are not discernible above $T \geq 35$ K (Fig. 2(b)). In Y, the broad bump feature in $J_c(H)$ identifies the second magnetisation peak (SMP) feature [50], whose onset is $H_{\text{SMP}}$ (see Fig. 2(b)). The SMP feature is usually associated with the transformation between quasi-ordered vortex solid (glassy) phases [51-54]**.** The $H_{irr}(T)$ is the $(H, T)$ region above which the $M(H)$ is nominally reversible. To further understand the nature of the pinning landscape in X and Y, we analyse the field-dependent pinning force.

Figure 2(b), inset, compares the pinning force density $F_p = J_c \times H$ for X and Y at 20 K. The data are analysed using Dew-Hughes scaling, $F_p/F_p^{\text{max}} \propto h^{\alpha}(1-h)^{\beta}$, with $h = H/H_{\text{irr}}$. The exponents $\alpha, \beta$ distinguish between $\delta l$-pinning (mean free path fluctuations, $[\alpha \sim (0 \ to \ 1); \beta \sim 2]$) and $\delta T_c$-pinning (local transition temperature variations, $[\alpha \sim (1 \ to \ 2); \beta \sim 1]$) [55,56]. Fig. 2(b), inset, shows that both samples exhibit an overall $\delta l$-pinning over the entire $H$ regime (see green dashed fit curve). Due to vortex matching with the periodic modulated crystal structure, X exhibits pronounced peaks in $F_p$ at a hierarchy of $r$ values of 1/17, 1/14, 1/10 @20 K around the average $\delta l$-pinning behaviour (also see SI-5 for the behaviour at 22.5 K). In contrast, Y exhibits a relatively smooth $F_p(H)$ response, with the maximum pinning force in X remaining approximately 3–5 times larger. As the temperature increases, the commensurability features progressively weaken, indicating a corresponding evolution of the vortex-pinning landscape. Below $T$ ~ 25 K, $J_c(H)$ of X exceeds that of Y, whereas above 25 K (SI-4, Fig. f, 65 K and inset) the trend reverses and $J_c(H)$ of Y becomes larger. This crossover indicates that the additional correlated pinning associated with the intrinsic structural modulation is effective predominantly below ~25 K, while at higher temperatures the vortex response is governed primarily by conventional random pinning.

In order to discern weaker vortex commensurability signatures in $M(H)$, we detrend the data by first determining a 100-point smoothed average $M(H)$ curve (red curve, Fig. 3(a), inset). From this, we determine the detrended $\sigma_{\delta M}(H)$ , which is the difference between the measured $M(H)$ and the smoothed curve (see SI-6). Figure 3(a) shows $\sigma_{\delta M}$ as a function of the inter-vortex spacing $a_0$ for X, showing a series of distinct peaks with a hierarchy of $r$ values (also see SI-6). Note that some of the weaker peaks were not clearly discernible in the raw $M(H)$. In contrast, Y (Fig. 3(c) and (d)) shows no discrete peak structure. Instead, $\sigma_{\delta M}(a_0)$ exhibits a broad, high-fluctuation window that narrows as temperature increases (also see SI-6). The peaks, at characteristic fields, correspond to a hierarchy of commensurability between vortex spacing $a_0$ and the structural modulation wavelength $\lambda_{sm}$, showing commensurability ratios $(r)$ ranging from $\sim 1/8$ down to $1/52$. Remarkably, as seen in the figures of SI-6 and Table I of SI-7, the crystal X resolves a fractional commensurability ratio as low as ~ $1/82$. The intrinsic structural modulation in the single crystal X, stabilises a hierarchy of low-fractional-filling commensurate vortex states that persist over an extended temperature range.

We next map commensurate and conventional vortex – pinning regimes in the $(H, T)$ plane for crystals X, Y. In the $(H, T)$ vortex phase diagrams, we map the commensurate vortex state regimes using the amplitude of $\sigma_{\delta M}$ determined at different $(H, T)$ (an e.g., Fig. 3(e), (f)). The $\sigma_{\delta M}$ values are given a colour scale. The $H$ values at which there are prominent peaks in $\sigma_{\delta M}(H)$, which can be tracked up to high $T$, and their corresponding $r$ values, along with $H_{\mathrm{irr}}(T)$ and $H_{SMP}(T)$ data points are indicated in this phase diagram. The $H_{\mathrm{irr}}(T)$ data demarcate the boundary above which thermal fluctuations dominate, causing vortices to overcome conventional pinning, resulting in reversible $M(H)$. This boundary is determined by fitting $H_{\mathrm{irr}}(T)$ to the expression $H_m(T) \approx 5.6 \left(\frac{C_L^4}{G_i}\right) H_{c2}(0) \left(\frac{T_c}{T}\right)^2 \left(1 - \frac{T}{T_c}\right)^2$, where $G_i = 10^{-2}$ is the Ginzburg number for BSCCO [27] and the Lindemann number $c_L = 0.17 \pm 0.01$ (dashed brown curve in Figs.3(e) and (f)). The $H_{SMP}(\mathrm{T})$ boundary is associated with disordering transformation within the vortex solid phase. The phase diagrams in Figs. 3(e) and 3(f) reveal a strikingly different evolution of the vortex response in crystals X and Y. In X, the enhanced $\sigma_{\delta M}$ regions appear as localised pockets within the vortex solid regime, with several fractional commensurate states persisting predominantly below $\sim 25$K. Whereas X develops discrete low-temperature commensurability pockets within the vortex-solid phase, Y retains its diffuse fluctuating pinning features with no specific commensurability features, extending deep into the thermal fluctuation dominated regime. The short-range (local) modulation feature in Y, does not exhibit commensurability. It collectively stabilises a strongly pinned vortex configuration which is presumably disordered but stable against the large thermal fluctuations in HTSC’s.

From our studies, the structural modulation $(\lambda_{SM})$ appears not merely as a crystallographic consequence of lattice mismatch, but as an electronically active structural landscape capable of organising collective vortex matter states. The characteristic commensurability ratios (seen in Figs. 2 and 3) originate from vortex sub-matching configurations generated by fractional filling of an intrinsic periodic pinning potential, generated via the periodically modulated structure in the crystal X. In contrast, $O_2$-annealing reduces the coherence of the structural modulation in Y, suppressing the discrete matching anomalies. This interpretation is consistent with the SAED results in Fig. 1, where sharp modulation satellites in X indicate a spatially coherent, quasi-periodic structural modulation, whereas the diffuse satellites in Y reflect reduced coherence following $O_2$-annealing (see also SI-1(e)). Correspondingly, Y exhibits broadened fluctuation-dominated magnetisation features over an extended field window (Fig.

3(c), (d)), indicating that the vortices experience a broader distribution of effective pinning spacings arising from residual modulation, strain disorder, and intrinsic point pinning. We refer to this regime as a multi-length-scale pinning landscape, in which no single characteristic length scale dominates the vortex response.

To capture the generic commensurability physics arising from a correlated modulation-induced pinning landscape [57] and hierarchical matching anomalies in X, we employ a minimal interacting vortex-lattice-gas type model similar to those previously used for periodic and quasiperiodic pinning arrays [58-62] (details in SI-8). Vortices in two dimensions on a $N_x \times N_y$ lattice (lattice grid spacing $s$ = 1 unit), interact via a screened logarithmic repulsion $V(r) = V_0 K_0(r/\lambda)$, while the intrinsic structural modulation is modelled through spatially correlated pinning sites of strength $U_p = -U_0$ with $p$ spacing (w.r.t $s$), defining the characteristic pinning modulation length scale. We set $\lambda = 4$ (w.r.t $s$), $V_0 = 5$ and $U_0 = 2V_0$ (see fig.4(a) inset and SI-8). Low-energy vortex configurations at fixed filling fraction $f$ were obtained using simulated-annealing Monte Carlo minimisation. The model reproduces commensurability effects through step-like anomalies seen in the incremental vortex addition energy, $\delta\epsilon(N_v) = E(N_v) - E(N_v - 1)$ (Fig. 4(a), empty circles), where energy is $E = \sum_i U_p(i) n_i + \frac{1}{2}\sum_{i \neq j} V_{ij}\, n_i n_j$, $n_i = 0, 1$ is the vortex occupation variable of a site $i$, $N_v = \sum_i n_i$. The primary matching condition occurs near $f_m \sim 1/p^2$, corresponding to one vortex per modulation cell (see Fig.4(c)), while higher-order anomalies arise from fractional filling and interstitial vortex configurations[40].

For ($p = 3$), the calculated configuration at filling ($f = 1/9$) corresponds to the primary commensurate state, in which vortices occupy the minima of the structural pinning potential (Fig. 4(c), inset). At lower filling, ($f = 1/18$), only half of these pinning minima are occupied, giving rise to a fractional submatching configuration (Fig. 4(b)). At ($f = 2/9$), additional interstitial vortices appear while retaining partial spatial order (Fig. 4(d)). With increasing filling, the growing vortex–vortex repulsion progressively destabilizes these commensurate arrangements, favouring increasingly disordered interstitial configurations. These calculations illustrate how the competition between vortex–vortex interactions and a spatially correlated pinning potential generates primary, fractional and interstitial vortex configurations, providing a microscopic framework for understanding the experimentally observed hierarchy of matching features.

Importantly, the experimentally observed commensurability ratios, extending from ($r \sim 1/8$) down to ($r \sim \frac{1}{82} \approx \frac{1}{81}$), show a striking correspondence with the fractional configurations generated by the model. In particular, the observed hierarchy is approximately consistent with the sequences, $r \sim \frac{1}{8} = \frac{1}{2}\left(\frac{1}{2^2}\right) = \frac{1}{2}(\frac{1}{p^2})$ with $p$ = 2, and $r \sim \frac{1}{81} = \frac{1}{9}\left(\frac{1}{3^2}\right) = \frac{1}{9}(\frac{1}{p^2})$, with $p$ = 3, corresponding to $r \sim 1/8$ and $r \sim 1/81$, respectively, the latter being close to the experimentally resolved lowest ratio of 1/82. This correspondence suggests that the observed hierarchy is related to progressively reduced occupation of the periodic pinning sites. The observed ratios can be parametrized as, $r \sim \eta \, f_m'$, where $\eta = g/h$ is a rational filling factor and $f_m' = 1/(p')^2$ is the primary matching condition associated with a characteristic pinning period $p'$. The corresponding values of $\eta$ and $p'$ for the experimentally observed matching ratios at 15 K and 20 K are summarized in Table II of SI-7. The resulting characteristic pinning periods are consistent with those considered in our minimal interacting-vortex simulations. For the BSCCO-2223 lattice parameters, $a = b$ = 5.4 Å and $c$=37Å, with typically $p'$ranging over 2,3,4 upto 5 correspond to periodic pinning spacings of approximately 11($2a$) upto 29 ($5a$) Å, respectively, in the (ab)-plane. Notably, in crystal X, the $p' = 2$ and 3 spacings are approximately half the structural-modulation wavelength, $\lambda_m \sim 28$ Å, whereas the $p'$=5 spacing is nearly equal to $\lambda_m$. This correspondence supports a connection between the intrinsic structural modulation and the fractional commensurate pinning. Although this minimal vortex–vortex and vortex–periodic-pin interaction model produces fractional matching configurations, the magnitude of the jumps in the incremental energy $\delta\epsilon$ becomes progressively smaller at low fractional fillings. This indicates that, within the model, the lowest-filling configurations are only weakly distinguished (energetically) from neighbouring competing arrangements. Thus, vortex–vortex repulsion and periodic pinning alone may not provide sufficient energetic stabilisation for the experimentally observed matching states at fractions well below 1/10. Nevertheless, clear and reproducible fractional matching features are observed in our crystals deep in this low-filling regime.

This is particularly intriguing because, at such low vortex densities, the stabilization of commensurate configurations becomes increasingly susceptible to competing disorder and alternative collective arrangements. The discrepancy points to a richer effective energy landscape arising from the interplay of structural modulation, associated spatial variations in the superconducting order parameter, anisotropic vortex interactions and collective vortex–pin coupling. In particular, the vortex system may accommodate competing periodicities through collective configurations involving phase slips, solitonic excitations and domain walls separating locally commensurate regions. Such possibilities are reminiscent of the commensurate–incommensurate physics and scenarios described by the Frenkel–Kontorova framework [41,44,63,64]. These additional degrees of freedom could provide alternative routes to stabilizing very low-filling vortex configurations beyond the conventional interplay of pairwise vortex interactions and periodic pinning. Our observations therefore open an experimentally accessible regime for investigating the additional physical mechanisms governing the stability of collective vortex states at very low densities.

The temperature–field maps further reveal how the character of the intrinsic structural landscape influences vortex organisation. For crystal X, the commensurability boundary ($H_{com}(T)$) (Fig. 4(e)) delineates the region in which discrete matching configurations remain identifiable. Beyond this boundary, interstitial vortices and thermal fluctuations increasingly compete with the structural pinning potential, confining well-defined commensurability pockets predominantly to the low-temperature vortex-solid regime. In crystal Y, where the structural modulation is less spatially coherent, the discrete commensurability features are replaced by a broad, diffuse vortex response extending over a wider field–temperature range. Together, these observations establish a correspondence between the spatial coherence of the intrinsic structural modulation and the character of collective vortex organization.

Taken together, our results demonstrate that intrinsic structural modulation in BSCCO can provide a self-organized correlated pinning landscape, producing a hierarchy of commensurate vortex states without lithographically fabricated pinning arrays. This reveals a complementary route to controlling collective vortex matter: rather than imposing an external periodic potential, the material's own structural complexity can organize interacting vortices into correlated configurations. Structural modulations, intergrowths and strain can thus serve not merely as sources of disorder, but as functional energy landscapes for stabilizing collective states.

More broadly, our findings suggest a materials-based design principle for quantum materials, in which intrinsic structural order can be exploited to engineer the energy landscapes governing collective phenomena. This perspective extends beyond vortex matter to other modulated systems, including charge-density waves and magnetic textures, where competing interactions and length scales determine collective ordering.

**Acknowledgements:** S.S.B acknowledges IIT Kanpur, DST-AMT, ANRF (ARG-2025-005316), GOI, India, S.M.K acknowledges UGC for funding and R.P.S. acknowledges ANRF-CRG/2023/00081.

# Figure and Figure captions:

……………………………………………………………………………………………………......

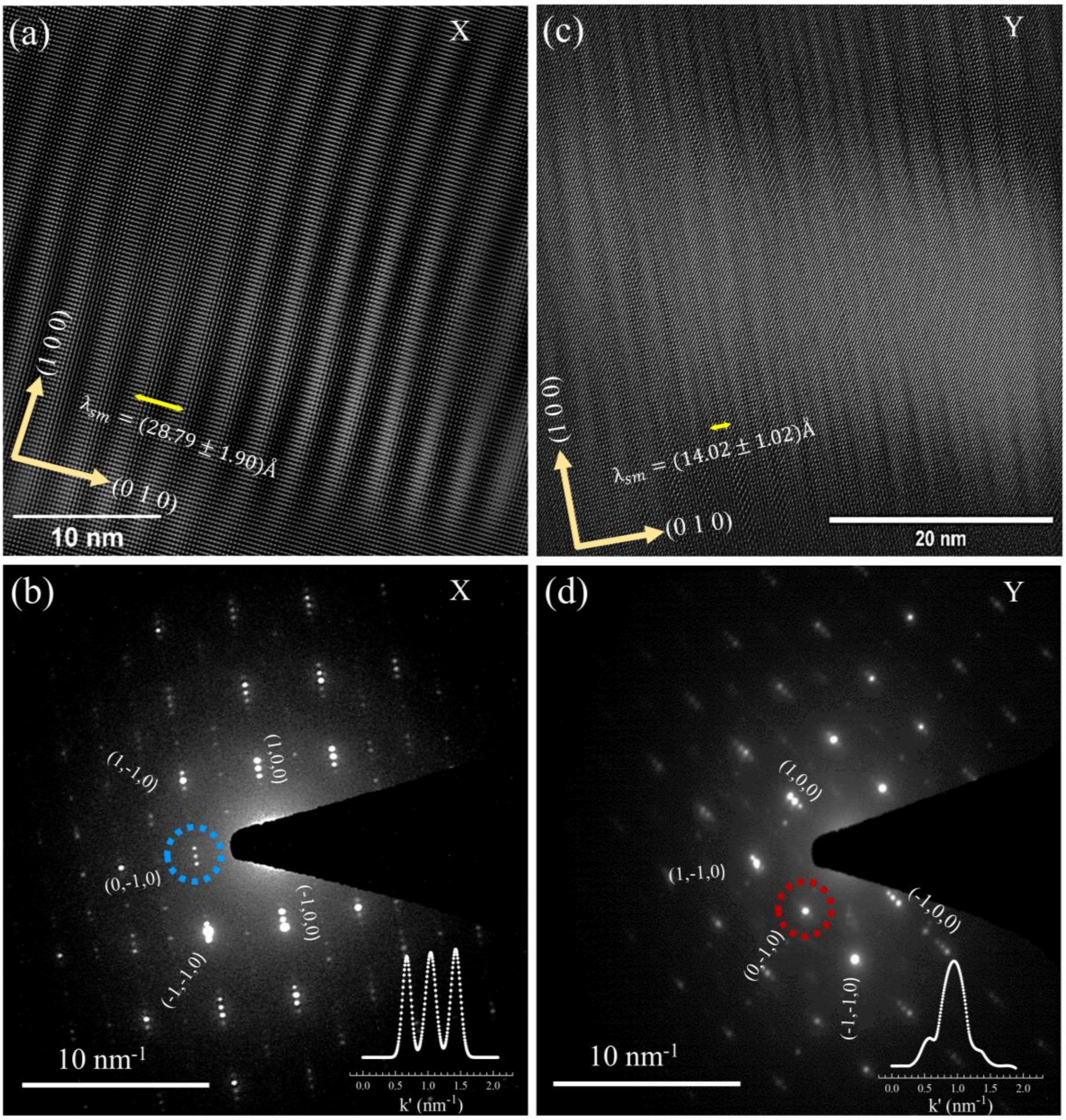

Figure 1:(a) HRTEM image of sample-X.(b) SAED diffraction spots of sample X. Characteristic satellite spots seen around the central spots, indicating structural modulation, also seen in (a) with spacing $\lambda_{sm}$. Inset: Intensity profile across the circled diffraction spots. FWHM of each peak is ~0.152$nm^{-1}$.(c) HRTEM image of sample Y, showing weaker structural modulation. (d) SAED diffraction spots of Y. Inset: Intensity profile across the circled diffraction spots. FWHM of each peak is ~0.238$nm^{-1}$. See text for details.

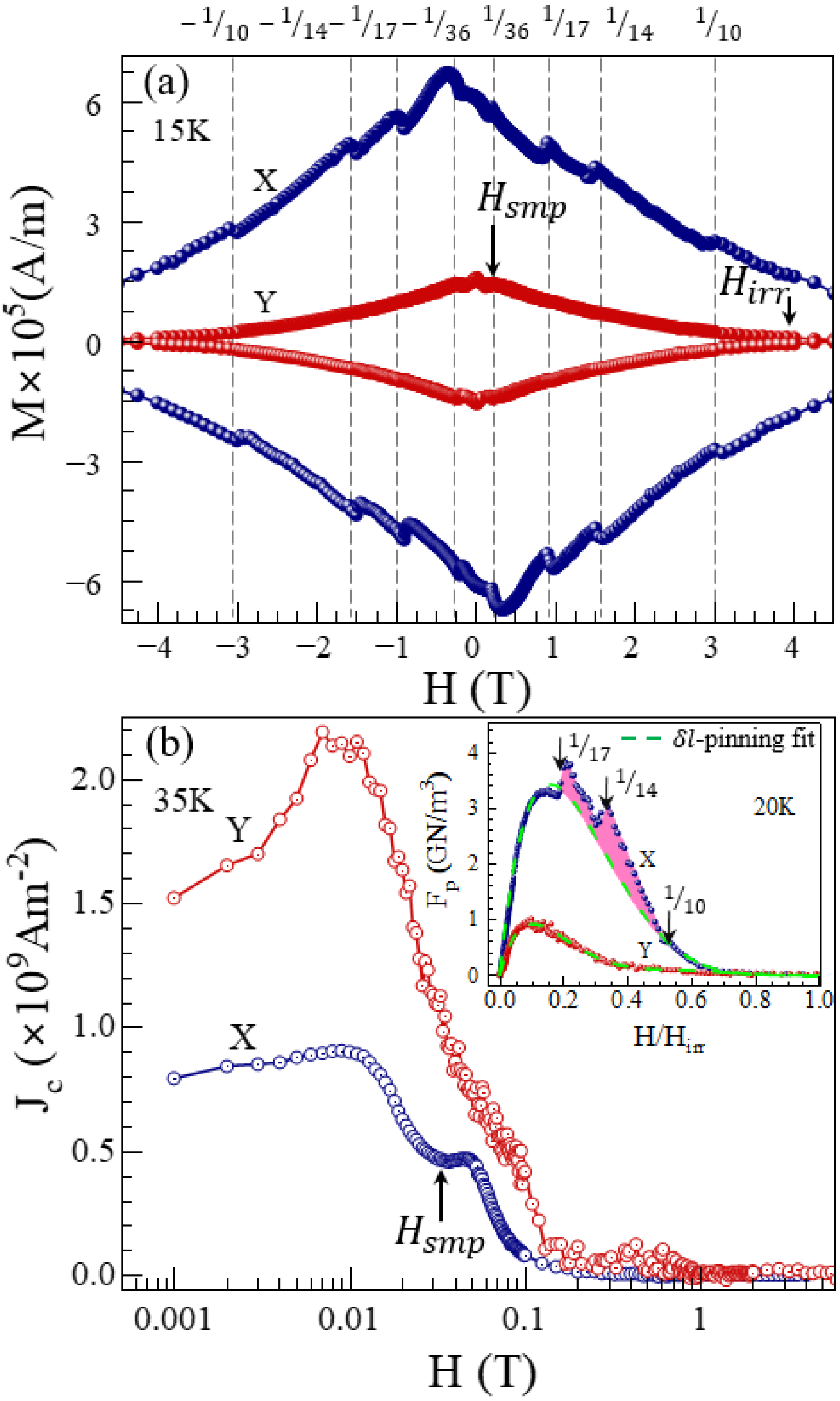

Figure 2: (a) comparison of $\mathrm{M}(H)$ loop of the sample-X and Y at 15K. Commensurability peaks for X are indicated by the dashed lines and identified with the commensurability ratio $r = {}^{1}/_{[a_0/\lambda_{sm}]}$, (see text for details). Characteristic fields $H_{irr}$ and $H_{smp}$ identified. (b) Comparison of $J_c(H)$ behaviour at 35K for samples X and Y. Inset: comparison of pinning force density $(F_p)$ vs reduced field $\left(h = {}^{H}/_{H_{irr}}\right)$ at 20K for X and Y. The data has been fit with $F_p(h)$ equation for $\delta l$-pinning mechanism (see text for details). The pink shaded region shows the deviation of commensurability peaks from the fit.

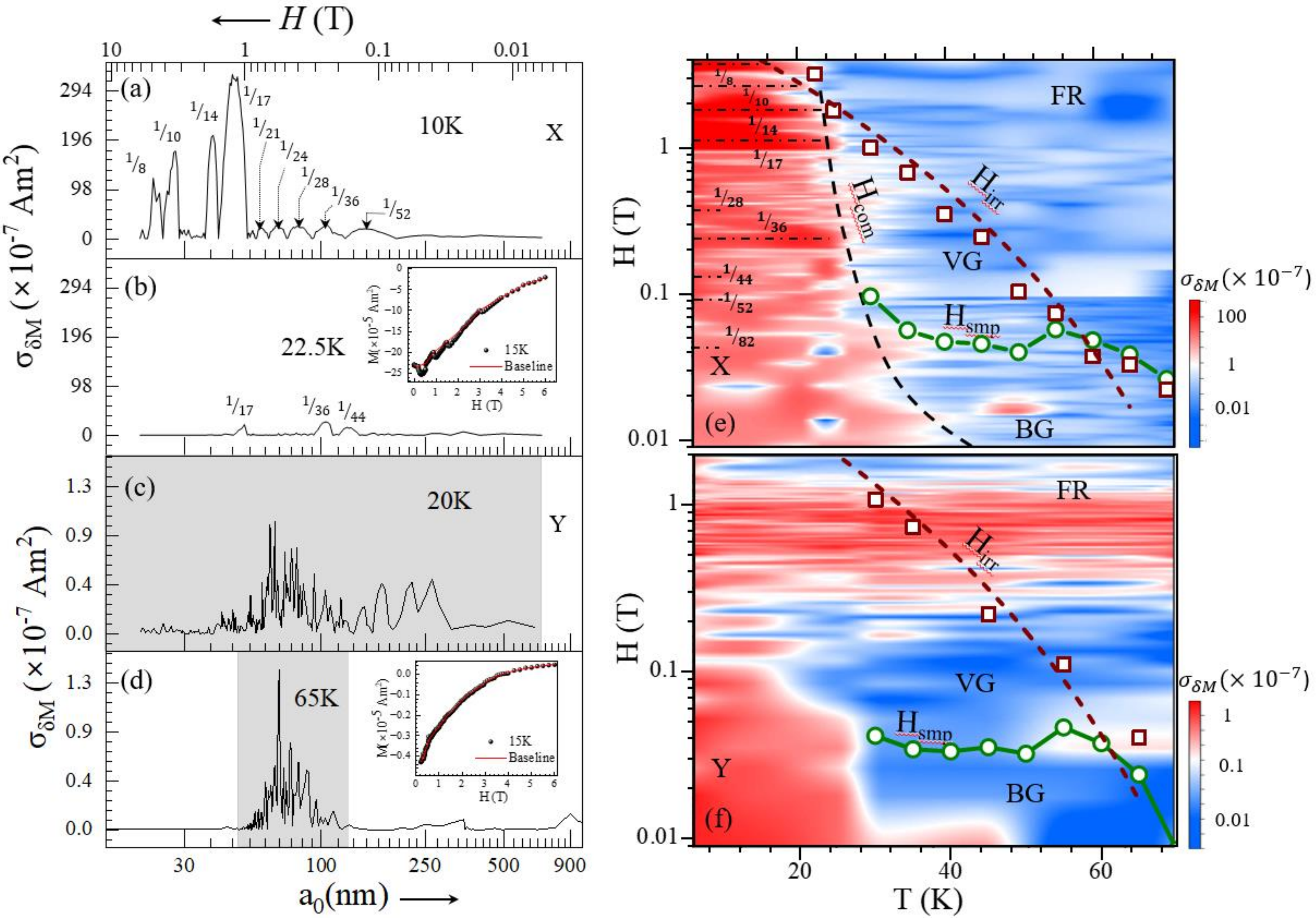

Figure 3: (a)-(d) shows the standard deviation $\sigma_{\delta M}$ versus $a_0$ obtained via the detrending analysis of forward $M(H)$ curve (see text for details) for samples X (10K (a), 22.5K (b)), and Y (20K(c), 65K(d)). Commensurability peaks are marked with their $r$ values. Insets of (b), (d) show the $M(H)$ data (black) and the smoothed average $M(H)$ curve (red) for X and Y, respectively. (e), (f) Phase diagrams of X and Y with the coloured contour plot of $\sigma_{\delta M}(H,T)$ respectively. The green empty circles represent the $H_{smp}(T)$ curve, separating Bragg glass (BG) and Vortex glass (VG) phases. The brown squares represent $H_{irr}(\mathrm{T})$, separating the VG phase from the thermal fluctuation-dominated regime (FR). The colour bar represents the strength of $\sigma_{\delta M}$. The curve $H_{com}(T)$ (dashed black line) is the boundary below which structural modulation-related pinning effects dominate.

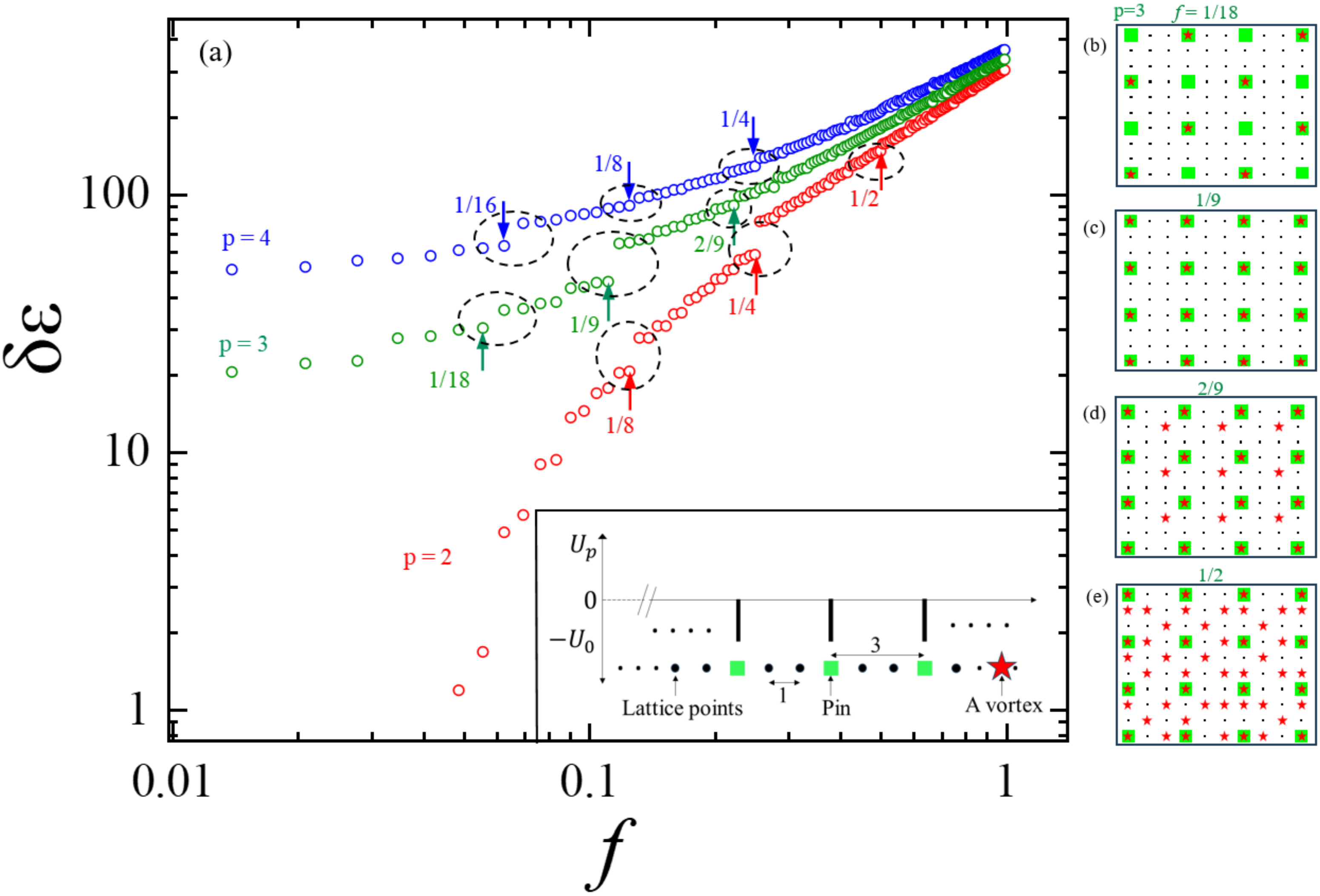

Figure 4: (a) calculations using simulated-annealing Monte Carlo minimisation procedure to give $\delta\epsilon$ versus $f$ for a $N_x = N_y = 12$ pinning sites lattice (see text for details). Inset identifies the model features (see text for details) (b) the vortex configuration for periodicity $p = 3$, with $f = 1/18$. (c) the vortex configuration for $p = 3$, with $f = 1/9$. (d) the vortex configuration for $p = 3$, with $f = 2/9$. (e) the vortex configuration for $p = 2$, with $f = 1/2$. Here the green squares represent the periodic pinning sites with $p = 3$ and the vortices are represented by red stars.

**Supplementary Information**

# Emergent correlated vortex states from intrinsic structural modulation in BSCCO single crystals

Sourav M. Karan[1], Tamoghna Chattoraj[1], Debanjan Bhattacharyya[1], Shashank Srivastava[2], Roshan K. Kushwaha[2], R.P.Singh[2], S. S. Banerjee[1,]*

[1]*Department of Physics, Indian Institute of Technology Kanpur, Kanpur, Uttar Pradesh 208016, India*

[2]*Department of Physics, Indian Institute of Science Education and Research Bhopal, Bhopal 462066, India*

***Corresponding author email ID: satyajit@iitk.ac.in**

## SI-1:

### (a) Sample-X: Single Crystal Growth

Single crystals were grown by the optical floating-zone method. Polycrystalline $Bi_{2.277}Pb_{0.218}Sr_{2.433}Ca_{2.128}Ca_3O_{10+\delta}$ was prepared by the solid-state reaction method. Powders of $Bi_2O_3$ (99.99% purity, Alfa Aesar), PbO (99.99% purity, Alfa Aesar), $SrCO_3$ (99.99% purity, Alfa Aesar), $CaCO_3$ (99.99% purity, Alfa Aesar) and CuO (99.99% purity, Alfa Aesar) were homogenized in a mortar and pestle and calcined at 820℃ for 24 hrs. The calcined powder was then sintered at 850 °C, close to the melting temperature of BSCCO, for 36 h and furnace-cooled slowly to room temperature. The resulting powder was hydrostatically pressed into feed and seed rods. Growth was carried out in a Crystal Systems Corporation optical furnace (model FZ-T-10000-H-VII-VPM-MII-PC). To densify the material, the feed rod was first pre-melted at [40 mm/h] with seed and feed rod rotation speeds of $15$ rpm. The main crystal growth was then conducted in air at a growth rate of 0.05mm/h. During growth, the feed rod and seed rod were counter-rotated at 22 rpm and 5 rpm, respectively, to maintain molten zone stability.

### (b) Comparison of XRD peak analysis of highly crystalline X and Y samples:

XRD comparison plots of samples-X and Y in the range $2\theta = (0 - 90)^{\circ}$, show that sample X consists of peaks originating from both the phases, Bi-2212 and Bi-2223. After $O_2$- annealing, some of the distinct peaks associated with Bi-2223, which were present in sample X (e.g. at $2\theta \sim 70^{\circ}$, dotted box regime), have vanished, implying that $O_2$-annealing of sample-X, leads to suppression of the Bi-2223 phase over the Bi-2212 phase. Also, the peaks present in both samples X and Y originate from the planes $(0\ 0\ l)$, suggesting the crystal growth has taken place along the c-axis. The sharpness of the XRD peaks represent the highly crystalline phases of both samples.

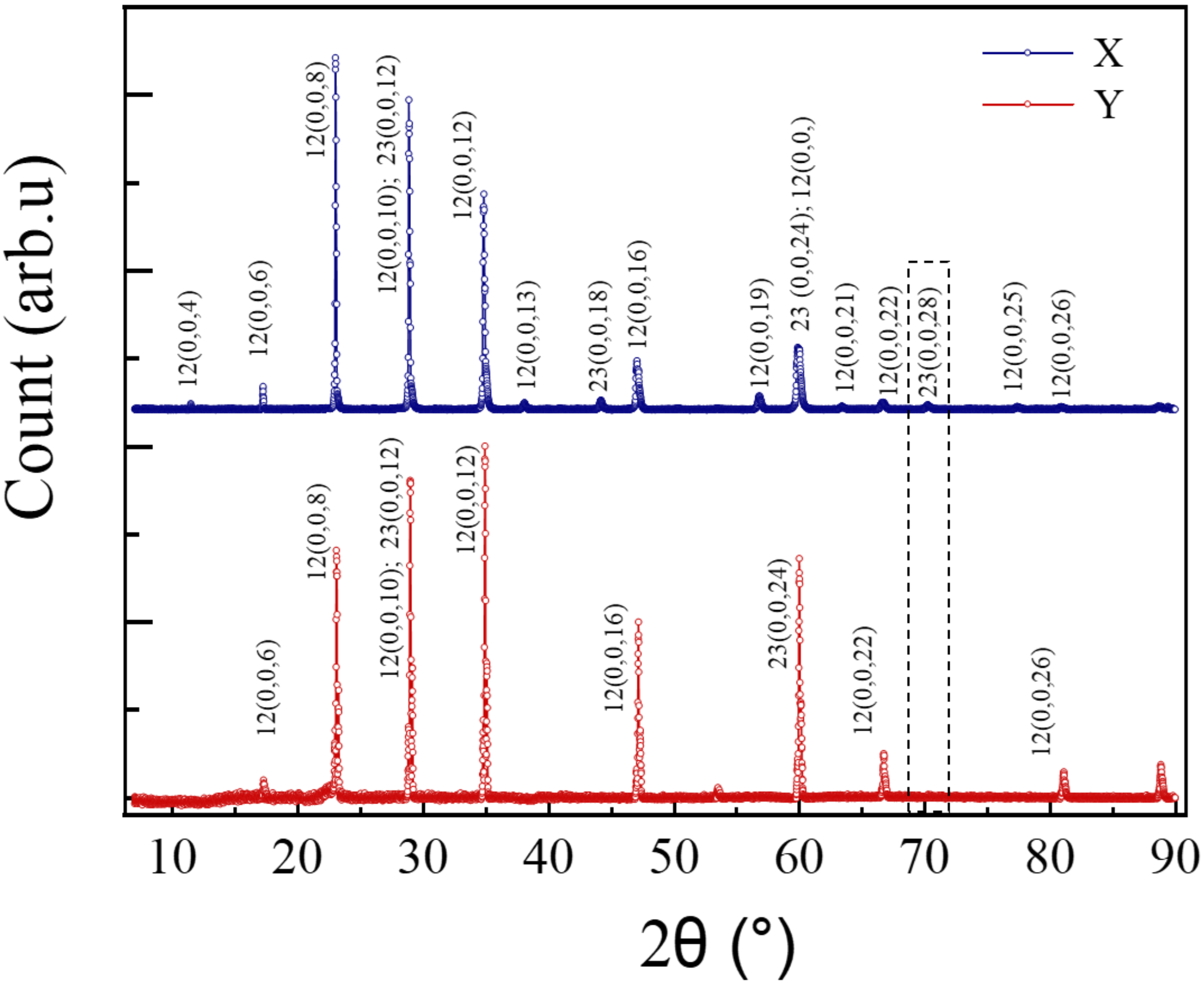

Figure SI-1(b): XRD peak analysis of the as-grown sample-X (blue data points), showing sharp peaks due to the presence of two different phases, Bi-2212 (indexed by “12”) and Bi-2223 (indexed by “23”). The sharp XRD peaks confirm that the crystals are highly ordered. Also, the peaks originate from $(0\ 0\ l)$ planes, as the samples are grown along the c-axis. XRD peak analysis of the $O_2$-annealed sample-Y shows the presence of peaks only due to phase Bi-2212, which implies that the phase Bi-2223 is suppressed as the samples are $O_2$-annealed. The peaks present in sample-Y are still sharp, implying the crystals are ordered, even after $O_2$-annealing for 22 days at 800℃.

### (c) Laue diffraction pattern of the sample-X single crystal, exhibiting highly crystalline as-grown samples:

Laue diffraction of the as-grown Sample-X crystals was performed in back-reflection geometry using a Photonic Science Laue diffractometer at IISER Bhopal, to determine the growth orientation. The incident X-ray beam was directed along the surface normal of the crystal. The diffraction spots were indexed using the Orient Express software, which identified the planes associated with the eight-fold symmetric reflections (indexed in the figure below). The pattern indicates that the crystal has grown along the c-axis, in agreement with the XRD results in SI-1(b).

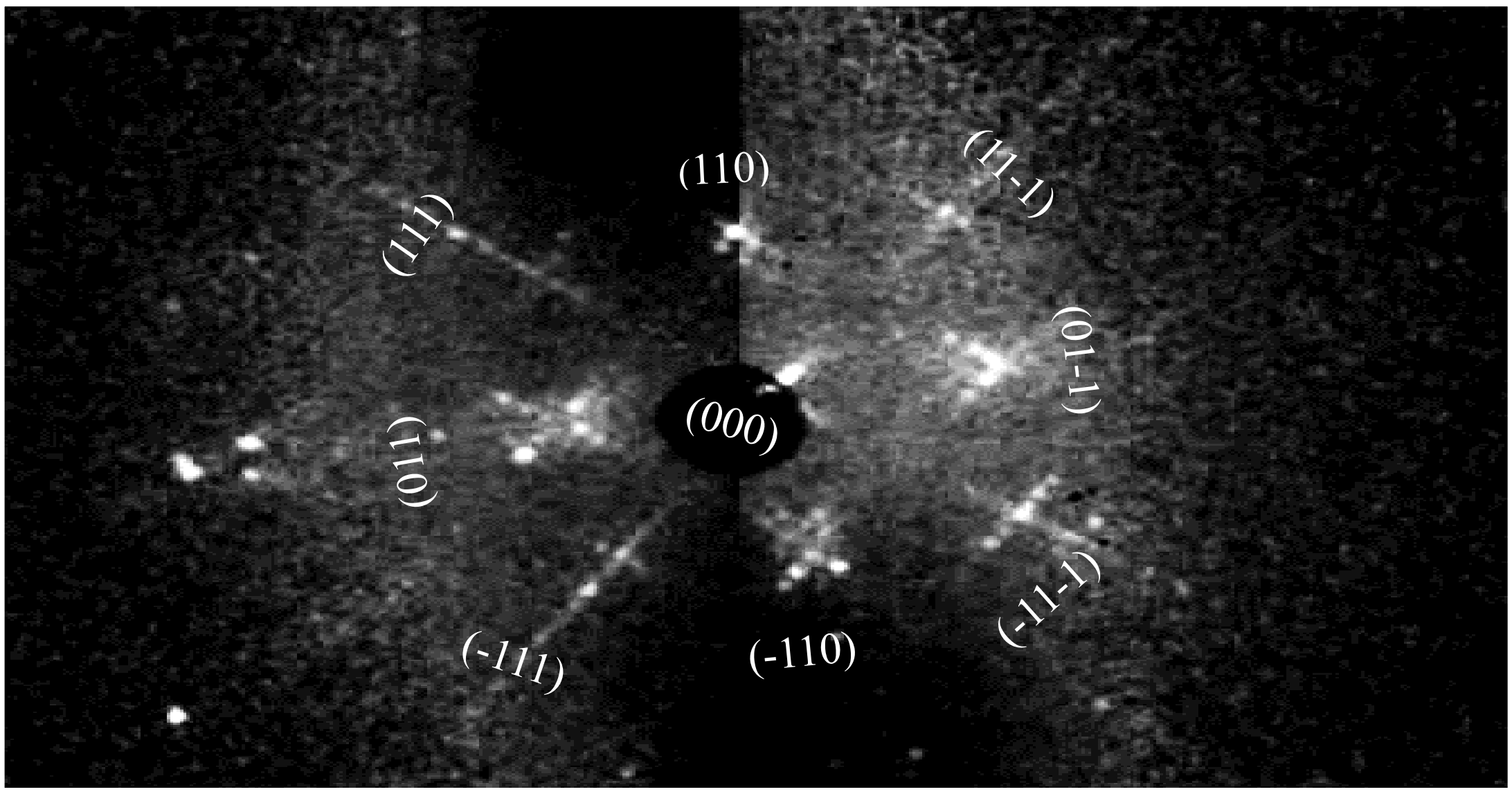

Figure SI-1(c): Laue diffraction spots with associated plane indexed for the sample-X single crystals. The analysis using “Orient Express” suggests that the crystal has grown along the c-axis, i.e., the X-ray beam is incident perpendicularly on the “ab” plane of the crystal.

## (d) Estimation of phase fractions of Bi-2212/Bi-2223 in the samples-X and Y from XRD peak analysis:

X-ray diffraction (XRD) on the single crystals shows sharp $(00l)$ reflections (see SI-1(b)), establishing *c*-axis oriented growth with high crystalline quality. Indexed Laue patterns (Fig. SI-1(c)) exhibit well-defined, symmetric spots consistent with single crystallinity, beam incidence along the *c*-axis, and low mosaic spread. The XRD data in SI-1(b), further reveal peaks at $2\theta = 44.8°, 69.6°$ due to the Bi-2223 phase in sample-X are absent in sample-Y, suggesting $O_2$-annealing-driven phase redistribution. A detailed analysis of the XRD peak around $60^\circ$ (see Fig. 1(b) and also the top panel shown below) shows that it comprises of three components: peaks at $59.839^\circ$ and $60.015^\circ$, due to Bi-2223 and Bi-2212, respectively, with an area (phase fraction) in a ratio of $\sim 1:3$, and a weaker satellite peak at $60.209^\circ$ arising from structural modulation (discussed later). XPS analysis (see SI-2) also confirms a Bi-2223:Bi-2212 ratio of $\sim 1:3$ in the sample-X crystal. In sample-Y, the multi-peak feature is retained (Fig. SI-1(d)), but the Bi-2223 contribution at $\sim 59.875^\circ$ is strongly suppressed, indicating a transition toward Bi-2212-dominated phase composition due to $O_2$-annealing. In sample-Y, the estimated phase ratio of Bi-2223:Bi-2212 is $\sim 1:6.4$.

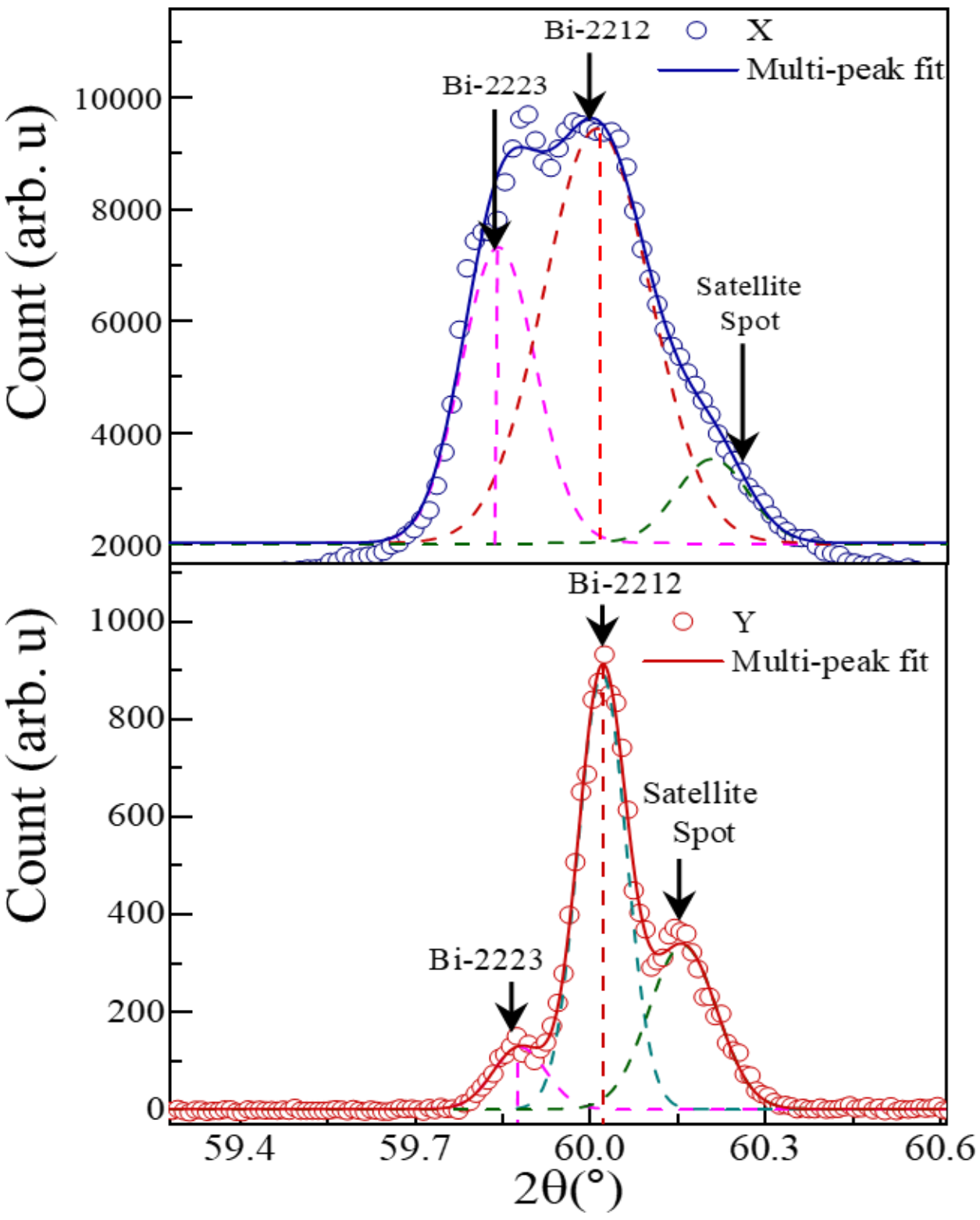

Figure SI-1(d). The top panel shows the XRD data of sample-X around $2\theta = 60°$. The multi-peak fit shows the presence of Bi-2223:Bi-2212 in a $1:3$ ratio. Also, there is a signature of satellite spot, represented by the peak on the right side. The bottom panel shows the XRD peak of sample-Y around $2\theta = 60°$. Also, it implies that the phase ratio of Bi-2223:Bi-2212 has dropped to $1:6.4$.

### (e) SAED pattern of sample-X and Y at different locations/spots of the samples:

SAED pattern of the sample-X in the top panel (Fig. SI-1(e)) shows that even at different spots, the two neighbouring satellite peaks are present (marked by a blue circle). These satellite spots are sharp, having a small FWHM (see Fig. 1(b)) and similar sharp peaks at different spots represent that the structural modulation is strongly coherent in sample-X. The bottom panel of the SAED pattern of the sample-Y shows that the satellite peaks are absent in some spots (Fig. SI-1(e), (iv)). In Fig. SI-1(e), (v-vi), the satellite spots become diffusive (red circular region), but the central spot remains bright in intensity. The line scan of the SAED spots in Fig.1(b), inset, of the main manuscript, shows that the avg. FWHM of sample-X is smaller than that of in sample-Y, in Fig.1(d), inset. This confirms that the loss of coherence I structural modulation of sample-Y after $O_2$-annealing. Whereas the sample-X retains the greater coherence globally

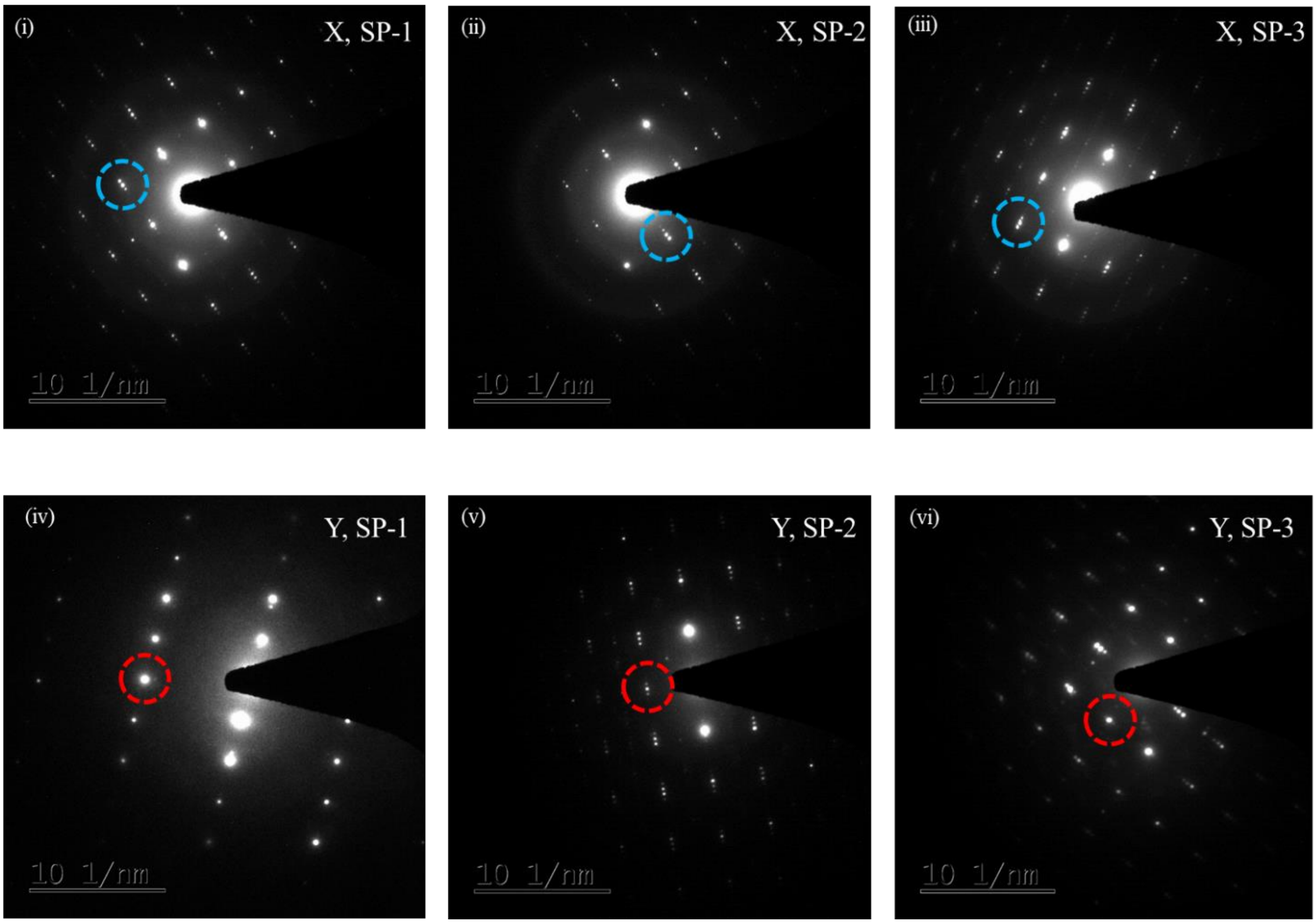

Figure SI-1(e): (i)-(iii) SAED pattern of sample-X at three different spots (SP-1, 2 and 3), respectively. The presence of sharp satellite peaks at different locations implies stronger coherence of the structural modulation present in sample X and these spots are marked by blue circles. (iv)-(vi) SAED pattern of sample-Y at three different spots respectively. The diffused spots show that the sample-Y, hosts structural modulation of weaker coherence and marked in red circle.

### (f) Line profile of HRTEM images of samples X and Y showing estimated structural modulation wavelength :

The line profile of the HRTEM data (black solid curve) of sample-X is shown in the top panel. The structural modulation wavelength $(\lambda_{sm})$ of the line scan was determined by selecting the maximum data point of each atomic peak of the line scan and fitting the set of values with a sinusoid (blue solid curve). Similarly, structural modulation wavelength of sample-Y was determined. The lower panel shows the comparison of the structural modulation wavelength of samples -X and -Y. It shows that the modulation wavelength of sample-Y is half of that of sample-X$\sim \left(\frac{\lambda_{sm}}{2}\right)$. This shows that the strain field related to different phase fraction of Bi-2212/Bi-2223 as determined through XRD peak analysis (see SI-1(d)) contributes to manipulate the structural modulation wavelength.

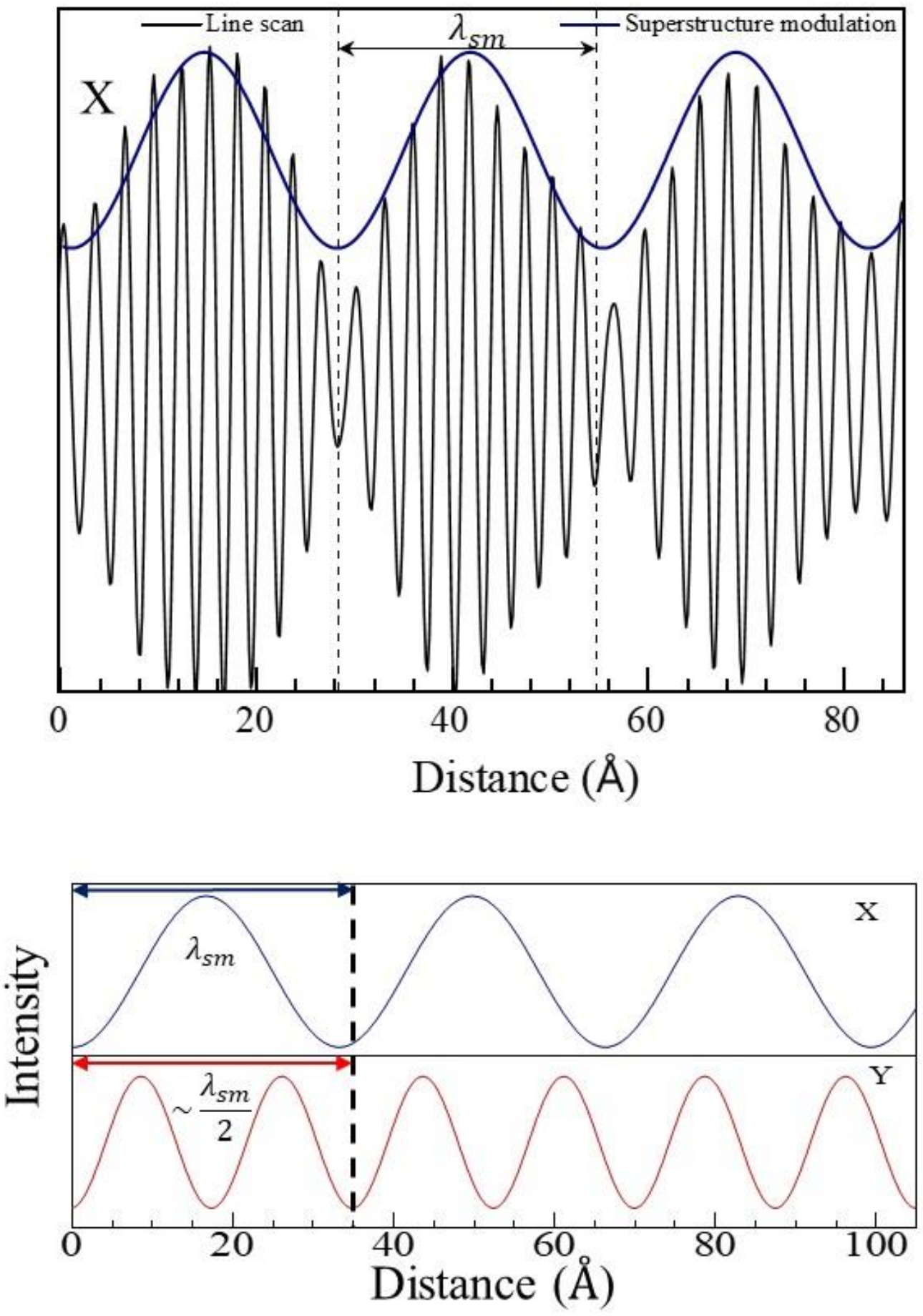

Figure SI-1(f): The top panel shows the line scan of the HRTEM image of the sample-X (yellow solid line in Fig. 1(a), of main manuscript). The line scan consists of a smaller wavelength enveloped by a longer wavelength of the structural modulation. The total line scan results, the structural modulation of mean wavelength $(\lambda_{sm}) = (28.79 \pm 1.90)$Å, in sample-X. Similar analysis, on sample-Y, suggests the modulation wavelength has reduced to $\sim\frac{\lambda_{sm}}{2} = (14.02 \pm 1.00)$ Å, as can be seen in the Fig.SI-1(f), bottom panel.

## SI-2. Estimation of Bi-2212/Bi-2223 phase percentage using XPS spectrum analysis of sample-X and the EDS elemental mapping shows the presence of Bi, Pb, Sr, Ca, Cu and O uniformly over the sample:

Using “CasaXPS” software, the ratio of atomic concentration of different elements (Bi, Sr, Ca, Cu and O) estimated from XPS spectrum (shown below in Fig. SI-2) …

Bi : Sr : Ca : Cu : O $= 4.35 : 4.44 : 3.03 : 4.47 : 43.80$

Considering Cu $= 3, \quad = 2.919 : 2.97 : 2.033 : 3.00 : 19.59$

This stoichiometric ratio is neither Bi-2212 nor Bi-2223, but it can be represented by a linear combination of the two phases mentioned…

$$= (2 : 2 : 1 : 2) + 0.45 \times (2 : 2 : 2 : 3)$$

Therefore, the atomic percentage of Bi-2212 phase $\left(\frac{1 \times 100}{1.45}\right)\% = 68.97\%$

and Bi-2223 phase is $\left(\frac{0.45 \times 100}{1.45}\right)\% = 31.03\%$

Hence, the ratio of the two phases Bi-2212 and Bi-2223 in the as-grown sample-X is $= 3 : 1$.

This ratio is similar to the phase ratio calculated from XRD area analysis, as shown in SI-1(d) in detail.

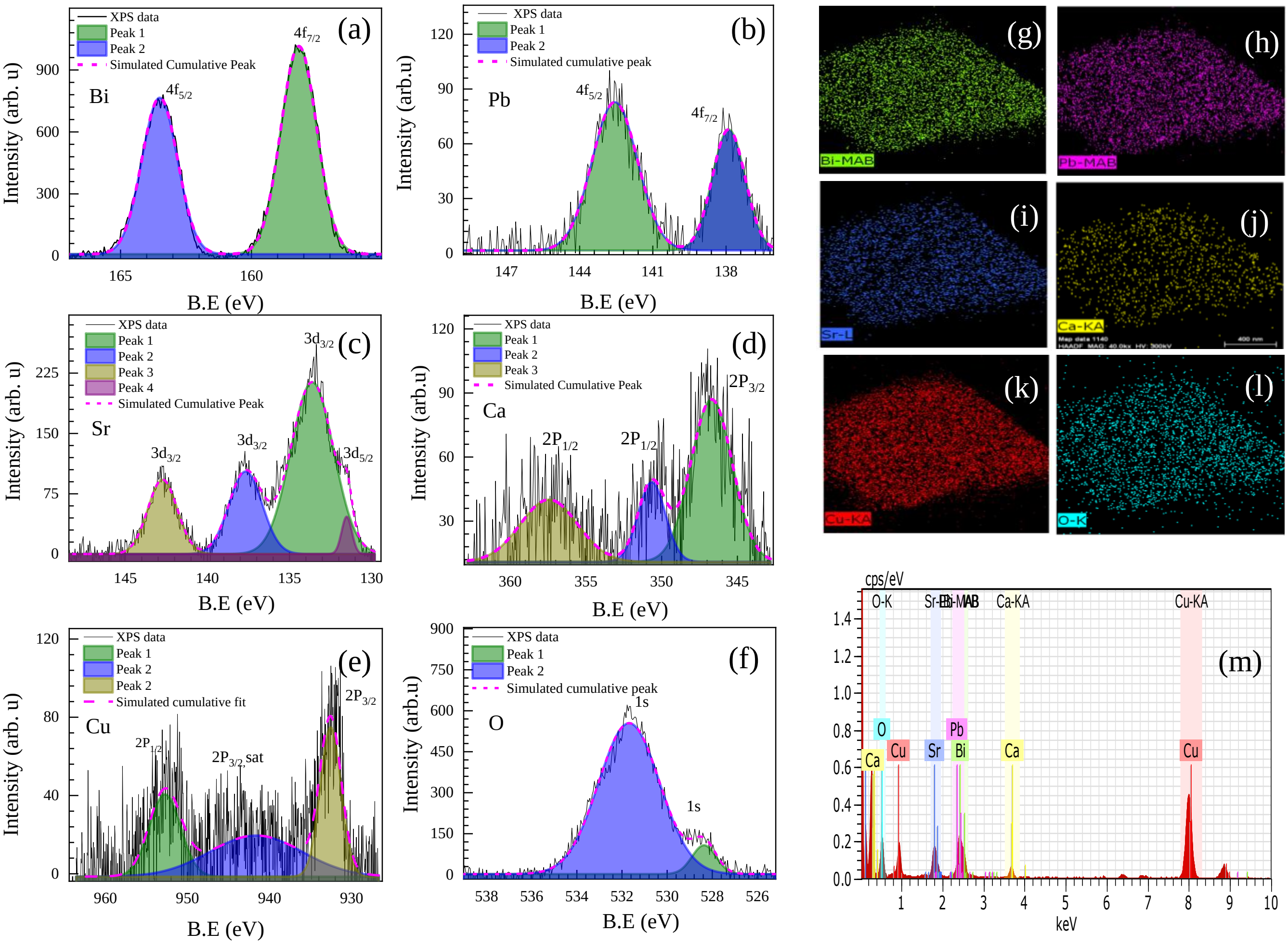

Figure SI-2: (a)-(f), shows the XPS spectrum analysis of Bi, Pb, Sr, Ca, Cu and O elements, respectively, with the peak position and the orbital state associated with that elemental peak are also indexed using the “Casa-XPS” software. (g)-(m), shows the EDS mapping of the individual elements (Bi, Pb, Sr, Ca, Cu and O) showing the presence of the individual elements uniformly over the sample.

## SI-3. $T_c$-determination of samples X and Y, using four probe transport measurements:

The Fig. SI-3 shows zero-field four-probe transport $\left(R_{xx}/R_N\,(T)\right)$ measurement on both sample-X and Y. The normalised resistance $(R_{xx}/R_N)$ with temperature (T) shows that sample-X also shows the onset of the average transition temperature at $T_c \sim 90 \pm 1$K, where the normal resistance $R_N = 0.12\Omega$ for sample X and $R_N = 0.15\Omega$ for sample Y. The sample-Y shows the onset of transition at $T_c \sim 77.4 \pm 1.0$K. So, the four-probe transport measurement suggests that both sample X and Y are superconducting below their associated transition temperature.

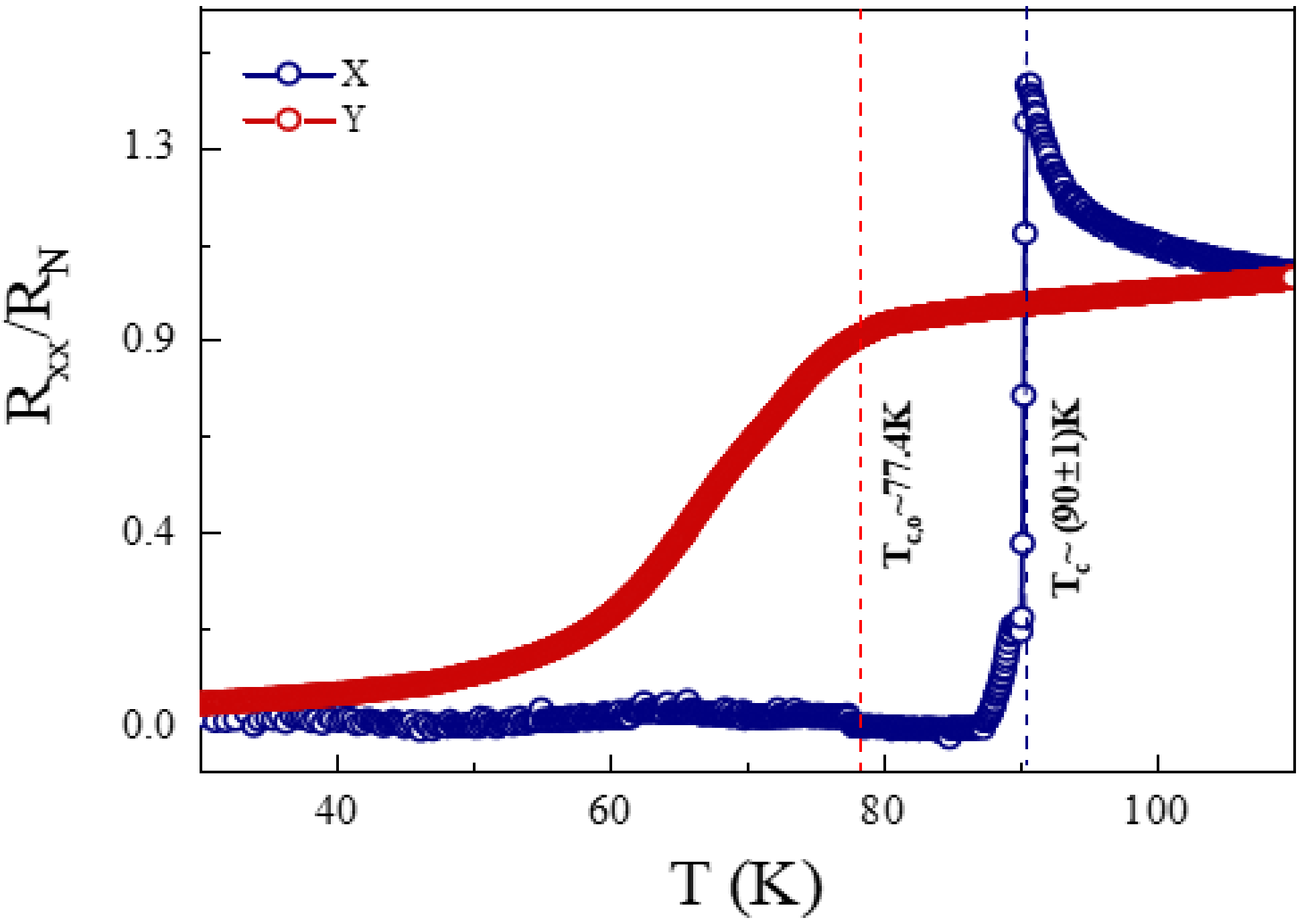

Figure SI-3: The electrical four probe transport measurement shows onset transitions of the sample-X at $T_c \sim 90 \pm 1K$. As the samples are $O_2$-annealed, in the sample-Y, the onset of transition is shown at $T_c \sim (74.4 \pm 1)K$.

## SI-4: $M(H)$ loops of sample-X at different temperatures and cross-over of critical current density due to cross-over in the nature of pinning:

Fig. SI-4(a), shows the $M(H)$ loop of sample-X, at 10K, with pronounced sub-fractional matching peaks around $0T$ at the commensurability fields and are indicated by its associated commensurability ratio ‘$r$’. The inset shows the critical current density $J_c(H)$, at 10K, derived using the Bean critical model. The $J_c(H)$, at 10K, also shows multiple sub-fractional matching peaks at commensurability ration value of $'r'$. Fig. SI-4(b), shows a comparison of $M(H)$ loops of sample-X and Y at 20K. The sample-X shows similar features as seen at 10K. The irreversibility fields where the $M(H)$-loops close for samples X and Y are denoted as $H_{irr}^{X}$ and $H_{irr}^{Y}$, respectively. Similar peak features were also observed at 22.5K, in Fig. SI-4(c). The $J_c(H)$ comparison of sample-X and Y at 15K is shown in Fig. SI-4(d). It shows $J_c$, is higher in sample-X due to the dominant pinning by structurally modulated pinning landscape, compared to sample-Y. A similar story persists at 20K (see Fig. SI-4(e)). Beyond 25K, as the pinning due to the multi-length scale matching effect in sample-Y becomes dominant over sample-X’s intrinsic bulk pinning mechanisms, the $J_c(H,T)$ behaviour completely reverses (see, Fig.SI-4(f), inset) and hence the $J_c(H)$ for sample-Y becomes higher than sample-X (see Fig. SI-4(f)).

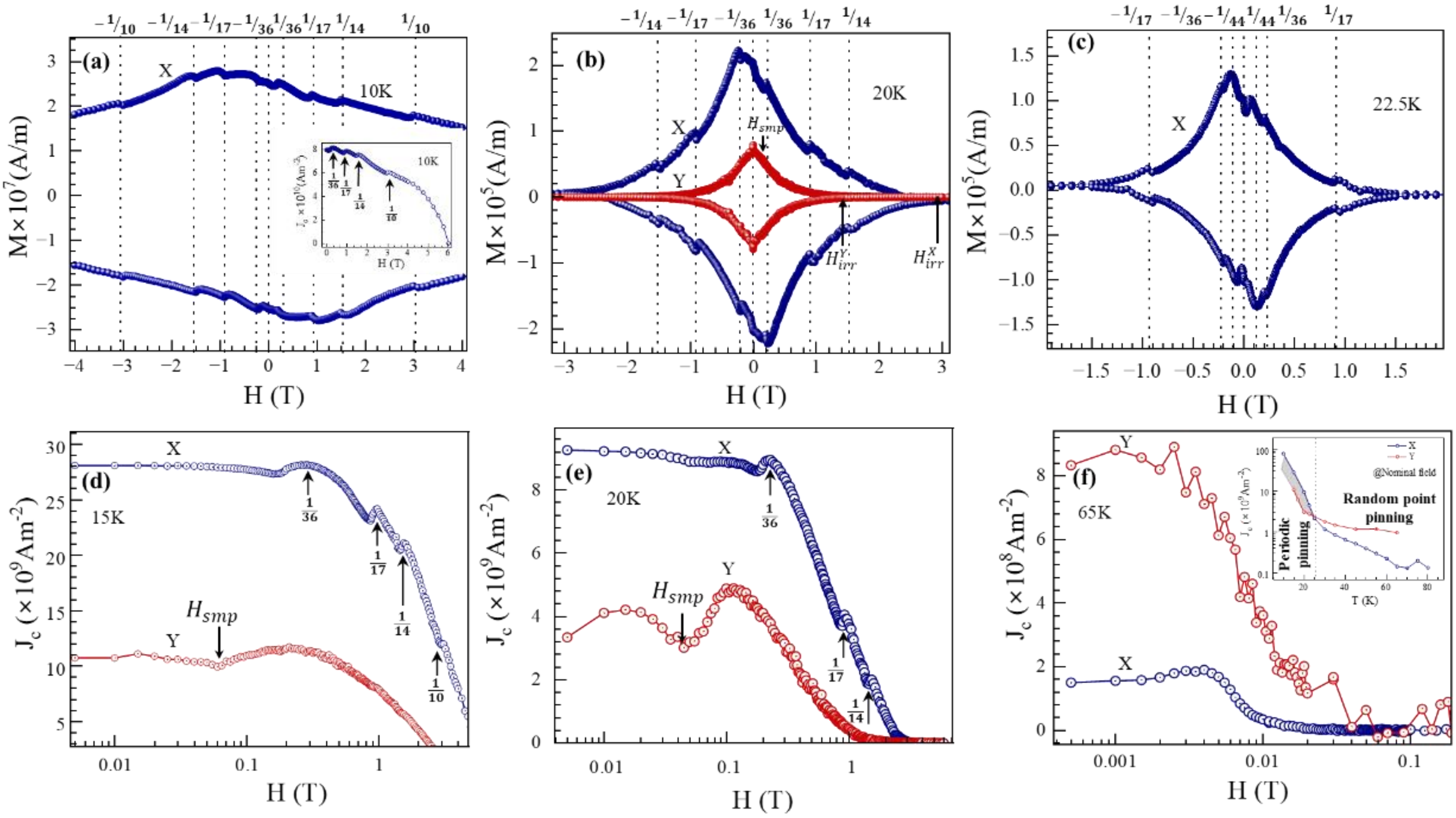

Figure SI-4:(a) and (c), represents the $M(H)$ loop of sample-X at 10K and 22.5K. The $M(H)$ loop consists of fractional sub-matching peaks around $0T$ at the commensurability fields indicated by commensurability ratio $r$. (a), inset, shows $J_c(H)$, of sample-X at 10K, which also consists of distinct peaks at the same characteristic fields and are also marked by the associated commensurability ratio ‘r’. (b) shows comparison of $M(H)$ loops of sample X and Y at 20K. Here also, the distinct peaks are visible for sample-X, but the $M(H)$ loop of sample-Y shows fluctuations within the same window. (d)-(f) shows comparison of $J_c(H)$ at 15K, 20K and 65K, respectively. $H_{smp}$ represents the onset of the second magnetization, defining vortex phase transitions from Bragg glass (BG) to Vortex glass (VG). (f), inset, shows the cross-over in $J_c(T)$at H→0T due to cross-over in pinning from periodic pinning to random point pinning.

## SI-5: Pinning force scaling analysis of samples X and Y at different temperatures:

Fig.(a) shows a comparison of pinning force density$(F_p)$ as a function of reduced field $\left(H/H_{irr}\right)$ plots of sample-X and Y at 22.5K. It shows prominent fractional sub-matching peaks at the commensurability ratio $r$ of values $1/44$, $1/36$ and $1/17$. Whereas within the same field window, sample-Y shows fluctuations (the red shaded background represents the measure of fluctuation) in $F_p\left(H/H_{irr}\right)$ data. Both these samples follow $\delta l$-pinning (green dashed-line fit) at 22.5K, due to quasiparticles scattering from structural modulation, over the entire field window. This suggests that even if the coherence of the structural modulation is reduced in sample-Y, but they are still pinning active in sample-Y but at multi characteristic pinning length scale, unlike in sample-X, where the commensurability peaks are observed for a single characteristic length scale.

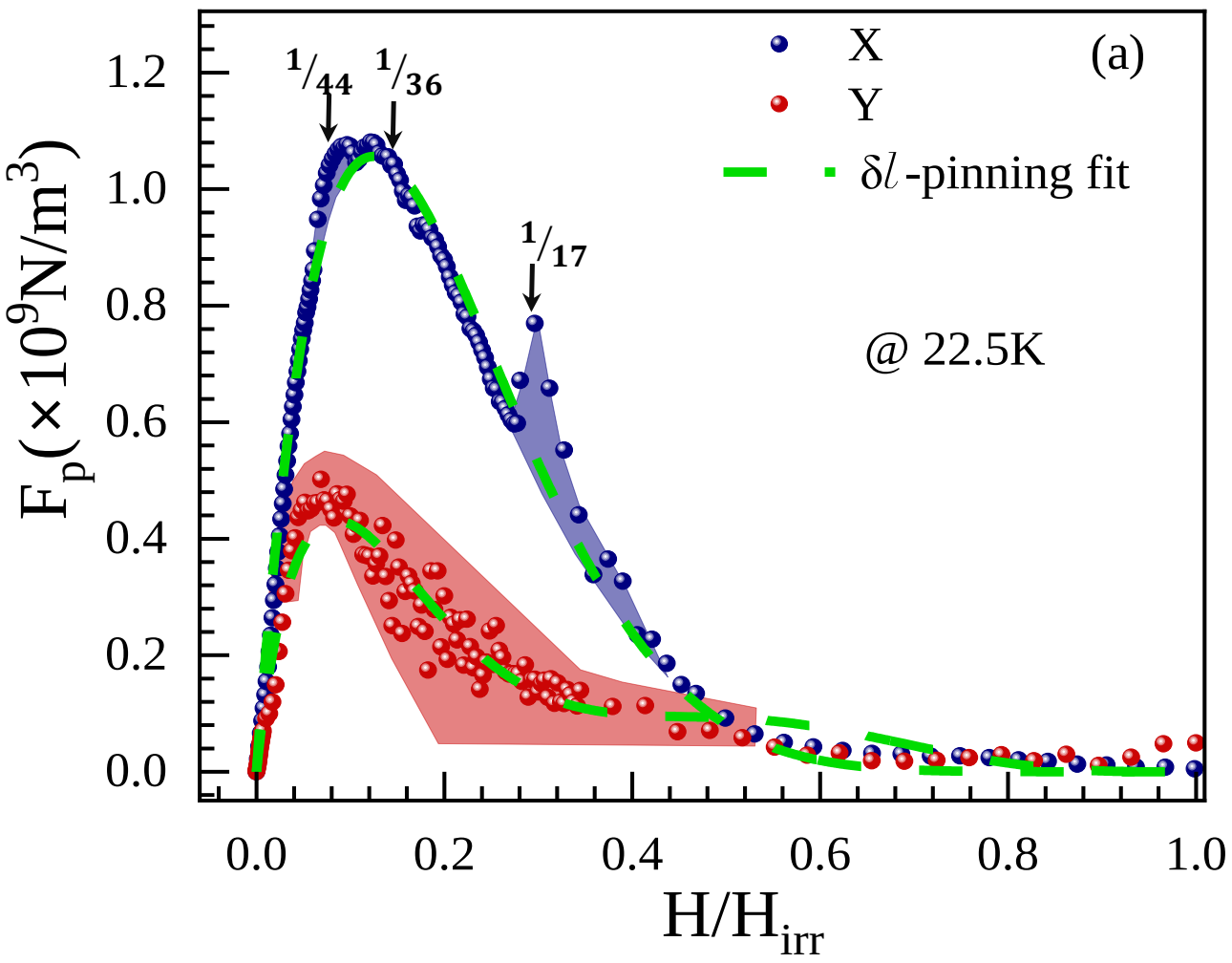

Fig. SI-5: (a) shows a comparison of $F_p\left({}^{H}/_{H_{irr}}\right)$ plots of sample-X and Y at 22.5K. Also, the green dashed lines show that both of them follow $\delta l$-pinning fit at 22.5K due to pinning by structural modulation.

## SI-6. Determination of deviation $(\boldsymbol{\sigma_{\delta M}})$ of the difference between the forward $\boldsymbol{M}(\boldsymbol{H})$ loop and it’s average baseline of sample-X:

Figures below show the method to determine the deviation $(\sigma_{\delta M})$ of the forward $M(H)$ loop. The constructed average baseline (red solid curve) is subtracted from the forward $M(H)$ data. Then the deviation $(\sigma_{\delta M})$ of the detrended magnetisation $(\delta M)$ from the baseline is estimated and their temperature evolution is shown below for sample-X and Y, respectively. This de-trending analysis unveils lower field structural modulation induced peaks for sample-X, prominently and they are marked with their commensurability ratio $r$. The observed commensurability peaks with commensurability ratio $r = \frac{1}{[\frac{a_0}{\lambda_{sm}}]}$ at $10K$ are identified by $1/8$, $1/10$, $1/14$ ,$1/17$,$1/21$,$1/24$, $1/28$,$1/36$ and $1/52$. As we the temperature is increased, some of the commensurability peaks vanishes under the dominated thermal fluctuation effect. Thus, at $22.5K$, the peaks are observed for $r$ values of $1/17$, $1/36$ and $1/44$. The peaks at r values $1/14$, $1/17$ and $1/36$ are observed consistently throughout the periodic pinning-dominated temperature window (see Fig. SI-4(f), inset). Whereas for sample-Y, the fluctuation window $(\sigma_{\delta M})$ is confined within a smaller field window (as shown by the shrinking coloured background). This suggests that due to a change in the structural modulation wavelength by $O_2$-annealing, the nature of the sub-matching effect switches over from a single characteristic length scale in sample-X to a multi-characteristic length scale in sample-Y.

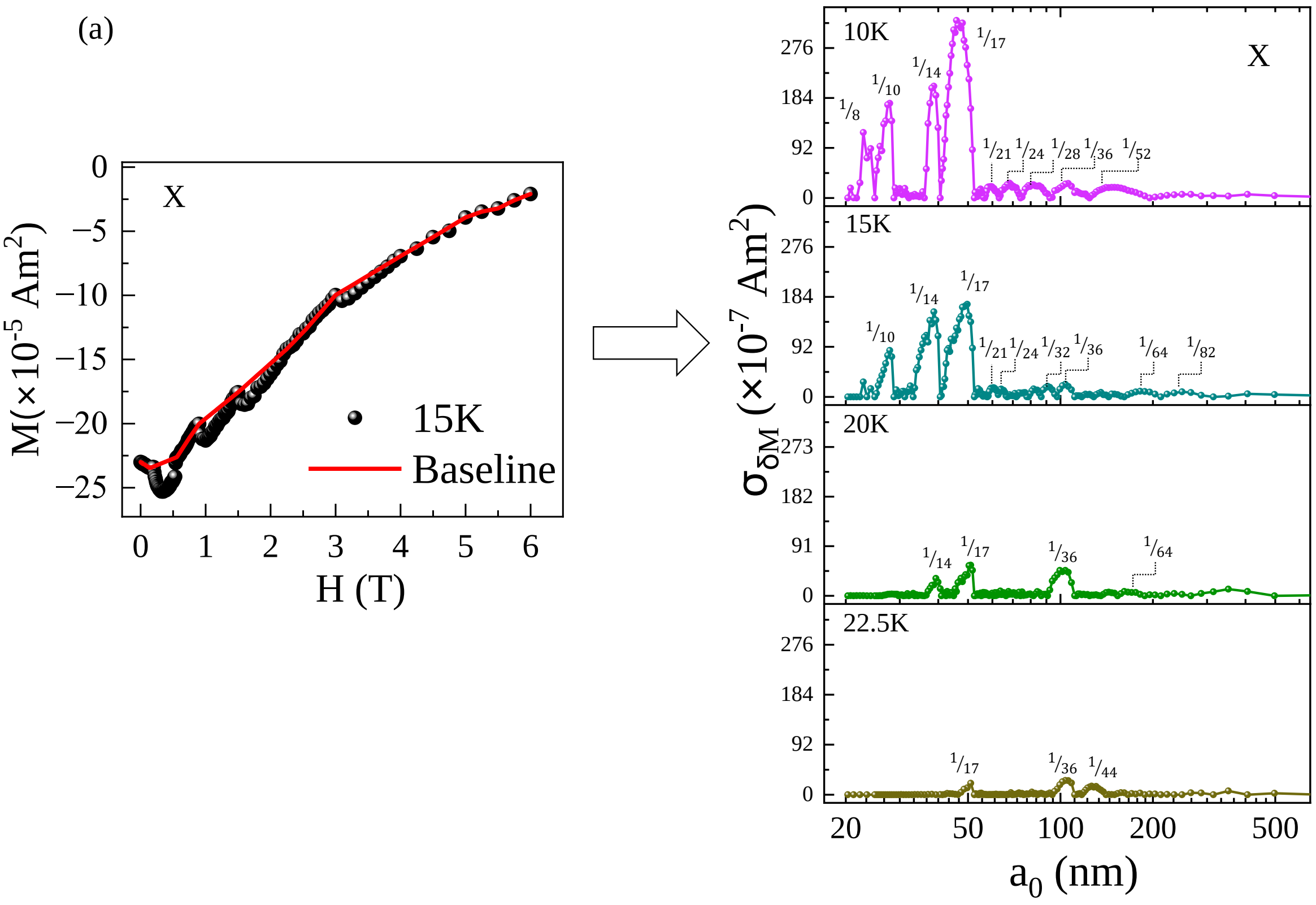

Fig. SI-6: (a), shows the $M(H)$ data of sample-X,in the 4$^{th}$ quadrant at 15K. The mean base-line, (red solid line) is subtracted from the raw data. The deviation $(\sigma_{\delta M})$ vs $H(T)$, at a difference temperature, is shown in Figure (a), right panel. It unveils some low field matching peaks apart from the main peaks discernible in raw $M(H)$ data. As, we move to higher temperatures, some of the sub-matching peaks, which were prominently visible at 10K, get suppressed and finally merge with the noise floor of the data due to dominant thermal fluctuation.

(b)

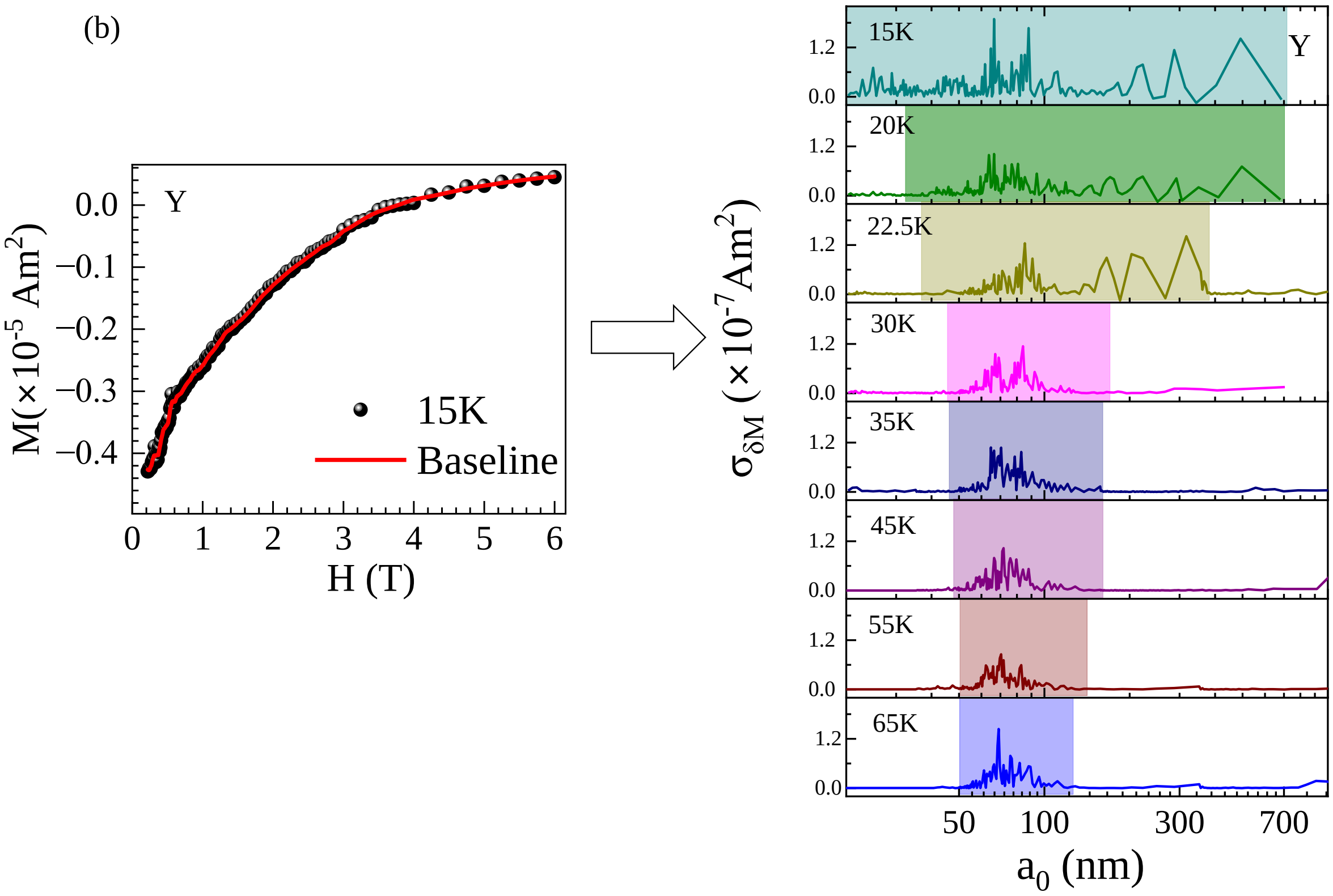

Fig. SI-6: (b), shows the $M(H)$ data of sample-Y, in the $4^{th}$ quadrant at 15K. The mean base-line, (red solid line) is subtracted from the raw data. The deviation $(\sigma_{\delta M})$ vs $H(T)$, at different temperatures, is shown in Figure (b), right panel. It shows that as we go to higher temperatures (top to bottom), the fluctuation in $(\sigma_{\delta M})$ vs $H(T)$, gets confined to a narrower field window, as represented by shrinking coloured background.

## SI-7. Table containing the information regarding sub-fractional matching effect in sample-X at 15K and 20K, respectively:

Detrending analysis (as discussed in SI-6) of the magnetization $M(H)$ data reveals commensurability peaks with very small commensurability ratios $(r) \sim 1/50$ to $1/10$. Here, in the table below, we have listed the commensurability field and ratios, which were determined from the detrending analysis at temperature $15K$ and $20K$.

# Table-I

| Temp (K) | Commensurability field (T) | Inter-vortex spacing $(a_0)$ (nm) | $r = \frac{1}{n} = \frac{1}{[\frac{a_0}{\lambda_{sm}}]}$ |
| --- | --- | --- | --- |
| 15 | 0.039 | 246.87 | $1/(82 \pm 2)$ |
| | 0.071 | 182.85 | $1/(64 \pm 2)$ |
| | 0.226 | 102.73 | $1/(36 \pm 2)$ |
| | 0.27 | 94.06 | $1/(32 \pm 2)$ |
| | 0.512 | 68.25 | $1/(24 \pm 2)$ |
| | 0.648 | 60.68 | $1/(21 \pm 2)$ |
| | 0.970 | 49.62 | $1/(17 \pm 2)$ |
| | 1.57 | 39.05 | $1/(14 \pm 2)$ |
| | 3.09 | 27.80 | $1/(10 \pm 2)$ |

| Temp (K) | Commensurability field (T) | Inter-vortex spacing $(a_0)$ (nm) | $r = \frac{1}{n} = \frac{1}{[\frac{a_0}{\lambda_{sm}}]}$ |
| --- | --- | --- | --- |
| 20 | 0.083 | 169.63 | $1/(64 \pm 2)$ |
| | 0.2325 | 101.36 | $1/(36 \pm 2)$ |
| | 0.936 | 50.52 | $1/(17 \pm 2)$ |
| | 1.57 | 39.05 | $1/(14 \pm 2)$ |

Table-I: Table contains commensurability fields and their associated inter-vortex spacing $(a_0)$, and the commensurability ratio $r = \frac{1}{[\frac{a_0}{\lambda_{sm}}]}$ for two temperatures, 15K and 20K, respectively.

# Table-II

The experimentally observed commensurability ratios can be expressed in terms of fractional configurations of the periodic pinning landscape using the relation ($r \sim \eta f'_m$), where ($f'_m = \frac{1}{p'^2}$), $\eta$ is a rational fractional-occupation factor, and $p'$ characterizes the effective periodicity of the pinning configuration. In this description, $p'$ represents the effective spacing between pinning centres in units of the underlying crystallographic lattice parameter; thus, the corresponding spacing is ($p'a$) or ($p'b$), depending on the crystallographic direction considered, where $a$ and $b$ are the unit cell lattice parameters in the $ab$ plane of the crystal. The possible values of $p'$ inferred from the observed commensurability ratios extend from 2 to 5, corresponding to effective pinning periods spanning two to five unit-cell lengths. For example, the ratio $r \sim 1/50$ is consistent with $\eta$=1/2 and $p' = 5$. Importantly, a given experimental ratio need not correspond to a unique combination of $\eta$ and $p'$. For instance, $r \sim 1/64$ can be represented either by $\eta = 1/4$, $p' = 4$, or by $\eta = 1/16$, $p' = 2$. Similarly, $r \sim 1/36$ admits the possibilities ($\eta$, $p'$)=(1/4, 3) and (1/9, 2). Thus, the observed hierarchy permits several possible combinations of fractional occupation and effective pinning periodicity within this parametrization, rather than implying a unique microscopic assignment. Table II summarizes the possible combinations of $\eta$ and $p'$ considered for the experimentally observed ratios at 15 K and 20 K.

| **Temp (K)** | $\boldsymbol{r} = \frac{\mathbf{1}}{\boldsymbol{n}} = \frac{\mathbf{1}}{[\frac{\boldsymbol{a_0}}{\lambda_{sm}}]}$ | $r \sim \eta\ f_m', f_m' = \frac{1}{p^2}$ | $(\eta, \mathrm{p})$ |
|---|---|---|---|
| 15 | $1/(82 \pm 2)$ | $r \sim \frac{1}{81} = \frac{1}{9}\left(\frac{1}{3^2}\right) = \frac{1}{9}(\frac{1}{p^2})$<br>Or<br>$r \sim \frac{1}{80} = \frac{1}{5}\left(\frac{1}{4^2}\right) = \frac{1}{5}(\frac{1}{p^2})$ | (1/3, 3)<br>Or<br>(1/5, 4) |
| | $1/(64 \pm 2)$ | $r \sim \frac{1}{64} = \frac{1}{4}\left(\frac{1}{4^2}\right) = \frac{1}{4}(\frac{1}{p^2})$<br>Or<br>$\mathrm{r} \sim \frac{1}{64} = \frac{1}{16}\left(\frac{1}{2^2}\right) = \frac{1}{4}(\frac{1}{p^2})$ | (1/4, 4)<br>Or<br>(1/16, 2) |
| | $1/(36 \pm 2)$ | $r \sim \frac{1}{36} = \frac{1}{4}\left(\frac{1}{3^2}\right) = \frac{1}{4}(\frac{1}{p^2})$<br>Or<br>$r \sim \frac{1}{36} = \frac{1}{9}\left(\frac{1}{2^2}\right) = \frac{1}{9}(\frac{1}{p^2})$ | (1/4, 3)<br>Or<br>(1/9, 2) |
| | $1/(32 \pm 2)$ | $r \sim \frac{1}{32} = \frac{1}{8}\left(\frac{1}{2^2}\right) = \frac{1}{8}(\frac{1}{p^2})$<br>Or<br>$r \sim \frac{1}{32} = \frac{1}{2}\left(\frac{1}{4^2}\right) = \frac{1}{2}(\frac{1}{p^2})$ | (1/8, 2 )<br>Or<br>(1/2, 4) |
| | $1/(24 \pm 2)$ | $r \sim \frac{1}{24} = \frac{1}{6}\left(\frac{1}{2^2}\right) = \frac{1}{6}(\frac{1}{p^2})$ | (1/6, 2) |
| | $1/(21 \pm 2)$ | $r \sim \frac{1}{20} = \frac{1}{5}\left(\frac{1}{2^2}\right) = \frac{1}{5}(\frac{1}{p^2})$ | (1/5, 2) |
| | $1/(17 \pm 2)$ | $r \sim \frac{1}{18} = \frac{1}{2}\left(\frac{1}{3^2}\right) = \frac{1}{2}(\frac{1}{p^2})$ | (1/2, 3) |
| | $1/(14 \pm 2)$ | $r \sim \frac{1}{16} = \frac{1}{4}\left(\frac{1}{2^2}\right) = \frac{1}{4}(\frac{1}{p^2})$<br>Or<br>$r \sim \frac{1}{16} = \frac{1}{1}\left(\frac{1}{4^2}\right) = \frac{1}{1}(\frac{1}{p^2})$ | (1/4, 2)<br>Or<br>(1, 4) |
| | $1/(10 \pm 2)$ | $r \sim \frac{1}{8} = \frac{1}{2}\left(\frac{1}{2^2}\right) = \frac{1}{2}(\frac{1}{p^2})$ | (1/2, 2) |

| **Temp (K)** | $\boldsymbol{r} = \frac{\mathbf{1}}{\boldsymbol{n}} = \frac{\mathbf{1}}{[\frac{\boldsymbol{a_0}}{\lambda_{sm}}]}$ | $r \sim \eta\ f_m', f_m' = \frac{1}{p^2}$ | $(\eta, \mathrm{p})$ |
|---|---|---|---|
| 20 | $1/(64 \pm 2)$ | $r \sim \frac{1}{64} = \frac{1}{4}\left(\frac{1}{4^2}\right) = \frac{1}{4}(\frac{1}{p^2})$<br>Or<br>$r \sim \frac{1}{64} = \frac{1}{16}\left(\frac{1}{2^2}\right) = \frac{1}{4}(\frac{1}{p^2})$ | (1/4, 4)<br>Or<br>(1/16, 2) |
| | $1/(36 \pm 2)$ | $r \sim \frac{1}{36} = \frac{1}{4}\left(\frac{1}{3^2}\right) = \frac{1}{4}(\frac{1}{p^2})$<br>Or<br>$r \sim \frac{1}{36} = \frac{1}{3}\left(\frac{1}{4^2}\right) = \frac{1}{3}(\frac{1}{p^2})$ | (1/4, 3)<br>Or<br>(1/9, 2) |
| | $1/(17 \pm 2)$ | $r \sim \frac{1}{18} = \frac{1}{2}\left(\frac{1}{3^2}\right) = \frac{1}{2}(\frac{1}{p^2})$ | (1/2, 3) |
| | $1/(14 \pm 2)$ | $r \sim \frac{1}{16} = \frac{1}{4}\left(\frac{1}{2^2}\right) = \frac{1}{4}(\frac{1}{p^2})$ ,<br>Or<br>$r \sim \frac{1}{16} = \frac{1}{1}\left(\frac{1}{4^2}\right) = \frac{1}{1}(\frac{1}{p^2})$ | (1/4, 2)<br>Or<br>(1, 4) |

Table-II: Table contains of $\eta$ and $p$ values coming from follows $r \sim \eta\ f_m'$, where $\eta = g/h$ and $f_m' = 1/(p')^2$ at 15K and 20K.

## SI-8. Interacting Vortex Simulations and Energy Minimization:

To investigate the origin of the experimentally observed hierarchy of vortex matching and sub-matching anomalies, we employed a minimal interacting-vortex lattice model describing vortices occupying discrete sites on a two-dimensional lattice in the presence of a spatially correlated modulation-induced pinning landscape. Similar lattice-based interacting-vortex models have previously been used to study commensurability effects, fractional matching, and interstitial vortex ordering in periodic and quasiperiodic pinning arrays.

The simulations were performed on a square lattice of size

$$N_x \times N_y,$$

with total number of lattice sites

$$N_l = N_x N_y.$$

Typical calculations used

$N_x = N_y = 10$ or 12

Each lattice site may either be occupied or unoccupied by a vortex, represented by the occupation variable

$$n_i = 0,1.$$

The total number of vortices $N_v$ defines the filling fraction

$$f = \frac{N_v}{N_l}.$$

The total energy of a vortex configuration is written as

$$E = \sum_{i} (U_{p,i}) n_i + \frac{1}{2} \sum_{i,j} V_{ij} \, n_i n_j,$$

where $U_{p,i}$ is the local pinning potential, and $V_{ij}$ represents the intervortex repulsive interaction.

Periodic boundary conditions were imposed along both lattice directions using the minimum-image convention to minimize finite-size edge effects. The inter-vortex separation was calculated as

$$r_{ij} = \sqrt{(\Delta x)^2 + (\Delta y)^2}.$$

The intervortex interaction was modelled using a screened logarithmic interaction,

$$V_{ij} = V_0 K_0 \left( \frac{r_{ij}}{\lambda} \right),$$

where $K_0$ is the modified Bessel function of the second kind, $\lambda$ is the effective penetration depth, and $V_0$ sets the interaction scale. The simulations employed

$$\lambda = 4, V_0 = 5.$$

The interaction was truncated for

$$r_{ij} > 4\lambda$$

to reduce computational cost.

The intrinsic modulation-induced pinning landscape was represented through a spatially correlated array of pinning sites with local potential

$$U_{p,i} = \begin{cases} -U_0, & \text{pinning site} \\ 0, & \text{otherwise.} \end{cases}$$

The pinning strength used in the calculations was

$$U_0 = 10.$$

The characteristic modulation spacing was controlled through the parameter $p$, which determines the spacing between correlated pinning sites. The values used were

$$p = 2,3,4.$$

For a given filling fraction, commensurability effects arise when the vortex density becomes compatible with the characteristic spacing of the correlated pinning landscape. The primary matching condition occurs approximately near

$$f_m \sim \frac{1}{p^2},$$

corresponding to one vortex per modulation cell. Higher-order anomalies arise from fractional filling and interstitial vortex configurations.

Low-energy vortex configurations were obtained using simulated-annealing Monte Carlo minimization with Metropolis updates. For each filling fraction, a vortex configuration containing $N_v$ vortices was initialized and multiple independent minimization runs were performed. Random trial moves between lattice sites were generated and accepted according to the Metropolis criterion based on the corresponding energy change

$$\Delta E.$$

To improve convergence toward low-energy states and reduce metastable trapping, the converged configuration from a given filling fraction was used as the initial configuration for the subsequent filling fraction. For each filling fraction, the minimum-energy configuration and total energy were stored.

To identify commensurability anomalies, we calculated the incremental vortex addition energy

$$\delta\epsilon(N_v) = E(N_v) - E(N_v - 1),$$

where $E(N_v)$ is the minimized energy for a configuration containing $N_v$ vortices. Stable commensurate vortex configurations produce discrete anomalies and staircase-like features in $\delta\epsilon(N_v)$.

The simulations were performed by sweeping the vortex filling fraction from low to high filling,

$$N_v = 1 \rightarrow N_l - 1.$$

Representative vortex configurations corresponding to selected filling fractions were visualized to identify commensurate states, fractional filling configurations, interstitial vortex arrangements, and frustrated vortex configurations at larger filling fractions.

The model is intentionally minimal and is designed to capture the generic commensurability physics associated with intrinsic structurally correlated pinning landscapes containing one or more characteristic modulation length scales.